\documentclass[10pt,twocolumn,letterpaper]{article}
\usepackage{cvprstyle}
\usepackage{algorithm}
\usepackage{algpseudocode}
\usepackage{caption}
\usepackage{placeins}
\usepackage{array}
\usepackage{tikz}\usetikzlibrary{arrows.meta}

\newcommand{\backboneA}{Qwen3.5-9B}
\newcommand{\benchA}{BoundingDocs}
\newcommand{\benchB}{DOGR-Ga}
\newtheorem{lemma}[proposition]{Lemma}   %
\definecolor{good}{HTML}{00A651}\definecolor{bad}{HTML}{E8202A}\definecolor{attackours}{HTML}{FF7A00}
\newcommand{\good}[1]{\textcolor{good}{#1}}\newcommand{\bad}[1]{\textcolor{bad}{#1}}   %
\makeatletter
\renewcommand\paragraph{\@startsection{paragraph}{4}{\z@}{1.2ex \@plus .4ex \@minus .2ex}{-1em}{\normalfont\normalsize\bfseries}}
\renewcommand\subsection{\@startsection{subsection}{2}{\z@}{2.2ex \@plus .6ex \@minus .2ex}{1.2ex \@plus .2ex}{\normalfont\large\bfseries}}
\newcounter{subsubsubsection}[subsubsection]

\newcommand\subsubsubsection{\@startsection{subsubsubsection}{3}{\z@}{2ex \@plus .5ex \@minus .2ex}{1ex \@plus .2ex}{\normalfont\normalsize\bfseries}}
\let\l@subsubsubsection\l@subsubsection
\let\subsubsubsectionmark\@gobble
\makeatother
\newcommand{\bodyend}[1]{}   %

\newcommand{\fit}[1]{\adjustbox{max width=\columnwidth}{#1}}

\title{Inverse Grounding Under Attack:\\
       The Recurrent State of VLMs as a Security Surface}
  \author{Mikhail Tregubov\textsuperscript{1} \quad Pavel Kuznetsov\textsuperscript{1,$\ast$} \quad
          Yaroslav Starikov\textsuperscript{1,$\ast$}\\[3pt]
          {\normalsize\textsuperscript{1}SKB Kontur
          \quad \textsuperscript{$\ast$}Equal contribution}}
\date{}
\makeatletter
\renewcommand\@maketitle{\newpage\null\vskip -3.2em
  \begin{center}{\LARGE \@title \par}\vskip 0.8em
  {\large \lineskip .4em \begin{tabular}[t]{c}\@author\end{tabular}\par}\end{center}\par\vskip 0.4em}
\makeatother

\makeatletter
\g@addto@macro{\UrlBreaks}{\do\a\do\b\do\c\do\d\do\e\do\f\do\g\do\h\do\i\do\j\do\k\do\l\do\m
  \do\n\do\o\do\p\do\q\do\r\do\s\do\t\do\u\do\v\do\w\do\x\do\y\do\z\do\A\do\B\do\C\do\D\do\E
  \do\F\do\G\do\H\do\I\do\J\do\K\do\L\do\M\do\N\do\O\do\P\do\Q\do\R\do\S\do\T\do\U\do\V\do\W
  \do\X\do\Y\do\Z\do0\do1\do2\do3\do4\do5\do6\do7\do8\do9\do-\do.\do_}
\makeatother
\begin{document}
\maketitle

\begin{abstract}
A vision--language model reading a document is routinely handed a localisation hint --- a
bounding box from an OCR or layout model upstream, or from an annotator --- and treats it as
evidence it did not verify. We call reading such a box \emph{inverse grounding} and show
that it is a security interface: an attacker who
controls only those four integers breaks answers a VLM gives correctly without a
box: on Qwen3.5-9B its ANLS falls from $0.83$ with the correct box to $0.41$. A box acts through its \emph{authority}, which a correct and a random box
share and an attack raises, and its \emph{content}, which decides whether it helps or hurts; no signal we found inside the model
tells per item which content to trust, so filtering boxes does little better than dropping
them. We therefore defend inside the model. In hybrid backbones, whose linear-attention layers carry
an explicit recurrent state, the hint is written at the keys of its own tokens and its
influence reaches later reads only through their span, where authority is one direction and content a
low-rank rest. A training-free, norm-preserving permutation of the content, drawn afresh per request, keeps
the authority and makes the content less informative: the hint is moved rather than erased, and
a correct box still helps. Against an adaptive attacker re-run on the defended model, on the same backbone it
keeps $62\%$ of the benefit while recovering $73\%$ of the damage.
\end{abstract}

\section{Introduction}
\label{sec:intro}

A vision--language model asked about a document no longer needs to draw a box before it can
answer: the strongest models read a page end to end, and an explicit intermediate localisation step
has stopped being a prerequisite for extraction \cite{donut,pix2struct,qwen25vl}. That
settles the question for a box the model would produce itself, but not for a box produced
by something \emph{else}, which may carry evidence the model can benefit from.
Such a box helps when it is right, and it helps where help is needed: a correct hint
moves the model far more often on the items it was getting wrong than on the items it was
getting right, and most of the moves it causes are improvements
(\cref{sec:ana:diagnosis}).

\begin{figure}[t]\centering
\input{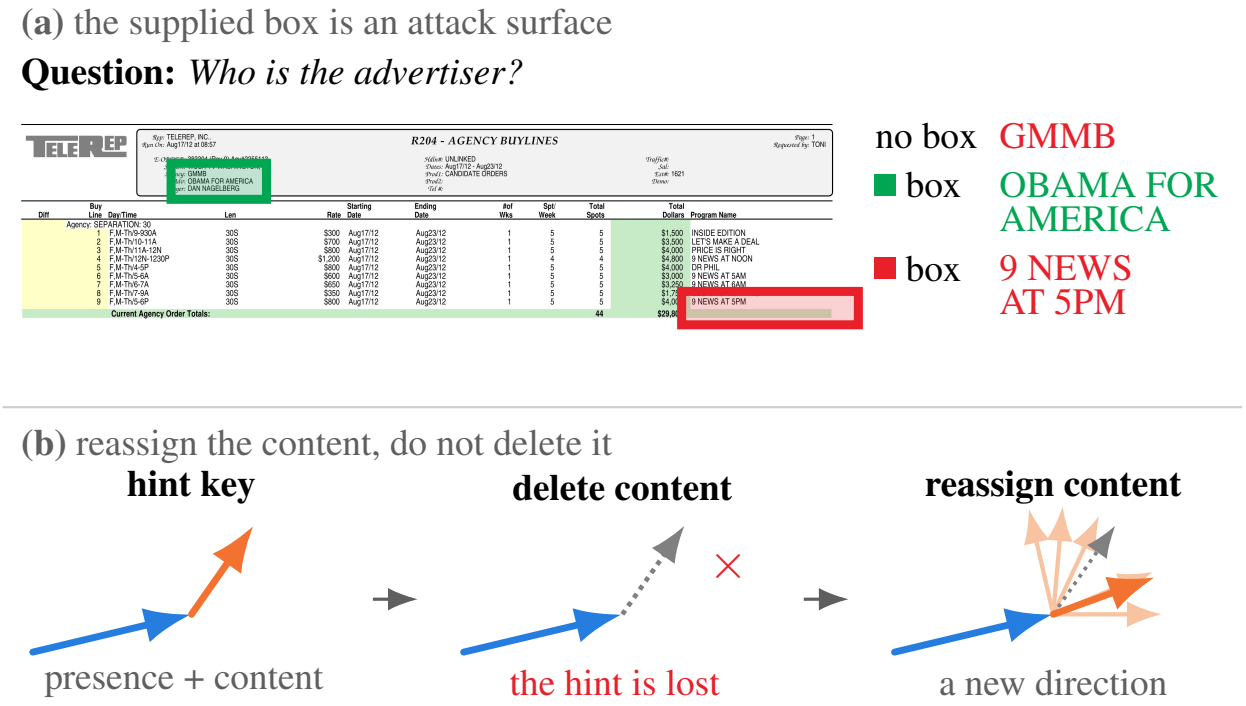}
\caption{(a) A box supplied with the question is evidence the model does not verify: the
correct box fixes the answer, a forged one changes it to another wrong one. (b) The operator keeps the part of the
hint's key that says a box was given and reassigns the part that says which box.}
\label{fig:concept}
\end{figure}

\paragraph{Scope: a box the model is given.}
We do not ask the model to generate coordinates. In many pipelines the box arrives with the
request, already made: by the OCR or layout VLM upstream that returned the page's text with
its boxes \cite{paddleocrvl,dotsocr,gotocr}, or by a human annotator. Nothing says how sure
its producer was or whether it acted honestly, and even a box made in good faith can be
wrong. Dropping the box is no answer either: on most of the hybrid backbones we study a
correct box is worth about $0.1$ in average normalised Levenshtein similarity (ANLS)
\cite{stvqa} ($+0.09$ to $+0.12$; \cref{tab:main2}). Work on localisation has asked how a
model \emph{produces} a region: interpretability found the information was there
\cite{mllmsknow,objloc}, and fine-tuning learned to emit coordinates
\cite{kosmos2,shikra,ferret,dogr}. Without such fine-tuning, a model's own grounding on documents
stays weak: asked to locate the answer it gives, Qwen3.5-9B \cite{qwen35} reaches a mean IoU of $0.19$ with the
annotated box on \benchA{} \cite{boundingdocs}. What a model does with a region it is \emph{given} ---
\emph{inverse grounding} --- has stayed to one side, and that is the side an adversary
reaches: whoever owns the upstream stage owns the hint, and nothing in the model checks it.

\paragraph{A box is an attack surface.}
To expose where a VLM is weakest when handed a box, we study its response in the most
extreme form: a box chosen by an adversary to break the answer. We therefore treat the
supplied hint as a security interface, and robustness to adversarial boxes as a task in
its own right. The attacker controls only the
box, through a compromised detector, layout service or annotation, and never touches the
page, the question or the weights. It is narrow, realistic and cheap, closer to indirect prompt
injection \cite{greshake} and retrieval poisoning \cite{poisonedrag} than to pixel-space
attacks \cite{imagehijacks,counterfeit}, and invisible to any defence that inspects the
image. A black-box search over those four integers breaks half of the answers our backbone
gives right without a box (\cref{tab:placement}).

\paragraph{Reassign, do not delete.}
We defend where the attack acts: inside the model. Hybrid backbones, now a common way to buy
long context cheaply \cite{jamba,kimilinear,rwkv7}, have linear-attention layers with an
explicit recurrent state \cite{gateddeltanet,deltanet,gla,mamba2}. There the hint's influence
can be located exactly: it is written at the keys of its coordinate tokens and reaches later
reads only through their span (\cref{prop:confinement}). Within that span one direction says only that a hint
is present, and the rest says which box it names (\cref{fig:concept}); the separation a defence needs is given by
the architecture, not learned. Shrinking the second part would partly delete the hint, costing
benefit when the box is correct without buying more recovery (\cref{sec:abl}). We reassign it instead, with a
norm-preserving permutation drawn per request. On Qwen3.5-9B this keeps $62\%$ of the benefit
of a correct box and recovers $73\%$ of the damage of an attack re-run against it. The operator can also act on the
residual stream, which every decoder has (\cref{sec:abl:resid}).

\paragraph{Contributions.}
\begin{itemize}\itemsep1pt\parskip0pt\leftmargin0pt
\item We formulate robustness of the \emph{supplied} localisation hint as a task: a threat
      model matching how document pipelines are assembled, and an adaptive attack re-run
      against every defence.
\item We show where the hint acts and why it cannot be filtered per item: its influence
      reaches later reads only through the span of its keys (\cref{prop:confinement}), is carried by a band of
      linear-attention layers, and is split there into a direction that says a box was given and one
      that says which; no signal we found inside the model tells a harmful box from a helpful one.
\item We give a training-free operator that keeps the first and reassigns the second by a
      norm-preserving permutation drawn per request, with one exposed control.
\item On the hybrid backbones and both benchmarks its sum of kept and recovered is
      $1.21$--$1.78$, against $1$ for any mix of keeping and dropping the box
      (\cref{tab:main2}).
\item Acting on the residual stream instead of the keys, the same operator applies to any
      decoder, full-attention backbones included (\cref{sec:abl:resid}).
\end{itemize}

\section{Related work}
\label{sec:related:body}

\paragraph{Intervening on representations.} Interventions inside a model usually act on one
fixed direction: steering adds it \cite{actadd,repe}, directional ablation removes it
\cite{refusaldirection}, and model editing rewrites an association localised to a few layers
\cite{rome,memit}. The part of a hint's key shared by every box behaves like such a direction,
and we keep it. What we change is the part the input controls, and we neither add to it nor
remove it: we move it at constant norm, drawing the move afresh per request as randomised
defences do \cite{randsmoothing,conitzer}.

\paragraph{Attacks and defences.} The closest attack \cite{ocradv} perturbs boxes through the
layout embeddings of OCR-conditioned encoders with gradients; we reach a generative VLM through
a prompt field by black-box search, and re-run it against every defence
\cite{obfuscated,adaptiveattacks}. \Cref{sec:related} reviews the rest.

\section{Problem formulation}
\label{sec:prelim}
\label{sec:prelim:task}

The model receives a page image $x$ and a question $q$ and produces an answer. A
localisation hint supplies a box $b \in \{0, \dots, 1000\}^4$ in the prompt as text, occupying a
contiguous span of tokens $\mathcal{T}$. We write $y_{+b}$ and $y_{-b}$ for the answers
produced with and without the box, $y^\star$ for the answer the benchmark annotates as
correct, and $b_{\textsc{gt}}$ for the region it annotates as that answer's location on
the page. Two parties act on the hint: an adversary that controls it (\cref{sec:prelim:threat})
and a defence, a transformation of the frozen model (\cref{sec:prelim:metrics}), scored
against the two trivial policies, keeping the box and dropping it (\cref{sec:prelim:trivial}).

\subsection{Threat model}
\label{sec:prelim:threat}

The adversary controls the box that enters the prompt --- a compromised detector, layout
service or annotation --- may query the model, and knows $y^\star$. It minimises an
\emph{attack objective} $J(b)$, any functional of the model's behaviour under the hint
that it can estimate from queries, over a budget $\mathcal{A}$ of admissible boxes.
The three budgets we report are representatives of
a continuum rather than a complete set: any box on the page, and
$\mathrm{IoU}(b, b_{\textsc{gt}}) \ge 0.1$ or $\ge 0.5$. Conditions are named by the box
supplied, and ``the attack'' unqualified means \textsc{adv-ps-any}, the strongest of
them; \cref{app:boxsources} lists every box source the paper uses.

\subsubsection{The attack}
\label{sec:prelim:attack}

We built a search for this setting: a black-box evolution strategy, which needs only
queries and no gradient, that optimises the four integer coordinates of the box directly,
as the discrete values that enter the prompt as digit tokens, with $60$ queries of $J$ per
item (\cref{app:attack}). The attack is judged by the ANLS of the decoded answer, but ANLS is
nearly flat over boxes --- most leave the answer unchanged --- so the search ranks candidates
by the smoothly varying $J(b) = \log p(y^\star \mid x, q, b)$ and only at the end keeps, among
the $5$ of lowest $J$, the one whose decoded answer scores worst. It starts from shifted and rescaled copies of the answer's box and
from boxes anywhere on the page, moves candidates in steps scaled to the box, and keeps them
inside the IoU budget by projection. Against a defence it is re-run with the defence in place, and the
score is taken on a draw it never saw. Gradient methods are possible as well: a digit can
be relaxed to weights over the digit embeddings. We tried both ways of using the gradient --- token substitutions ranked by it, as in greedy coordinate gradient (GCG) \cite{gcg}, and a relaxation projected to a valid box --- and both are weaker: GCG at the same $60$ queries
(undefended ANLS $0.61$ against $0.41$), the relaxation even at several times the compute
(\cref{app:attack:alt}). We therefore take the search as an effective and realistic
adversary.

\subsection{Scoring a defence}
\label{sec:prelim:metrics}

A defence is a transformation of the frozen model, published and therefore known to
the adversary, which best-responds to it: the search is re-run against each defended
configuration rather than transferred from the undefended model. A hint does two opposite
things, and a mean reports only their difference, so we score a defence on the two
populations that isolate them, with a correctness threshold $\tau = 0.5$ on ANLS: the \emph{benefit} split, items answered wrongly without a box and correctly
with $b_{\textsc{gt}}$ ($69$ for \backboneA{} on \benchA{}), and the \emph{attack} split, items
answered correctly without a box and wrongly under the attack ($554$). On each split the ANLS $\mathrm{N}$ of the defended model is
placed between two endpoints measured on the same items: $\mathrm{N}_{\varnothing}$ with no
box, and $\mathrm{N}_{\textsc{gt}}$ with the annotated box or $\mathrm{N}_{\mathrm{adv}}$ for
the undefended model under attack,
\begin{equation}
  \text{kept} = \frac{\mathrm{N} - \mathrm{N}_{\varnothing}}{\mathrm{N}_{\textsc{gt}} - \mathrm{N}_{\varnothing}},
  \qquad
  \text{recovered} = \frac{\mathrm{N} - \mathrm{N}_{\mathrm{adv}}}{\mathrm{N}_{\varnothing} - \mathrm{N}_{\mathrm{adv}}}.
  \label{eq:exp:norm}
\end{equation}

\subsection{Trivial policies}
\label{sec:prelim:trivial}

The two basic trivial policies are keeping the box, which gives
$(\text{kept}, \text{recovered}) = (1, 0)$ by construction, and dropping it, which gives
$(0, 1)$. Serving each
request with one policy with probability $p$ and with another otherwise keeps exactly the
$p$-mixture of their benefit, since kept is affine in the mean ANLS, and recovers at least
the $p$-mixture of their damage, since the adversary can do no better against the mixture
than against each alone. For the two trivial policies the mixture is exactly $(1-p, p)$:
without the box the answer does not depend on it, so the adversary's best box is the same.
Every such mixture lies on the line $\text{kept} + \text{recovered} = 1$. Therefore, for
our defence operator we use $\text{kept} + \text{recovered} > 1$ as the minimal required
criterion and report both coordinates (\cref{app:scoring}).

\section{Analysis}
\label{sec:analysis}

A box changes the answer or it does not, and a change helps or hurts. With
$\Delta(b) = \operatorname{ANLS}(y_{+b}, y^\star) - \operatorname{ANLS}(y_{-b}, y^\star)$ the
effect of a box on an item,
\begin{equation}
  \mathbb{E}[\Delta(b)] =
  \underbrace{\Pr[y_{+b} \neq y_{-b}]}_{\text{authority}} \cdot
  \underbrace{\mathbb{E}[\Delta(b) \mid y_{+b} \neq y_{-b}]}_{\text{content}}
  \label{eq:ana:factor}
\end{equation}
The identity is exact; what is empirical is which factor depends on the box. We call the
first the box's \emph{authority} over the model and the second its \emph{content}. This
section shows that authority barely depends on which box is given while content decides
the sign (\cref{sec:ana:diagnosis}), that no signal we found predicts the sign per item
well enough to filter on it (\cref{sec:ana:ceiling}), and where the hint enters the network
(\cref{sec:ana:depth}). Everything below is measured on our reference backbone, a
frozen \backboneA{}, on which every ablation is also run, over \benchA{} ($1{,}502$ questions) and \benchB{} \cite{dogr} ($596$); the
supporting tables are in \cref{app:analysis}.

\subsection{Authority is shared, content decides}
\label{sec:ana:diagnosis}

\begin{figure}[t]\centering
\includegraphics[width=\linewidth]{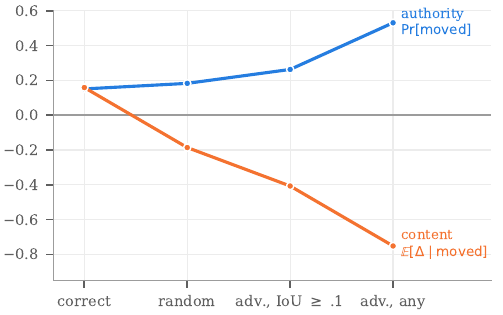}
\caption{The two factors of \cref{eq:ana:factor} across box sources (\backboneA,
\benchA, undefended): the authority $\Pr[y_{+b} \neq y_{-b}]$, how often the answer moves
(blue), and the content $\mathbb{E}[\Delta(b) \mid y_{+b} \neq y_{-b}] = \mathbb{E}[\Delta(b)] /
\Pr[y_{+b} \neq y_{-b}]$, the mean change of ANLS when it does (orange).}
\label{fig:factors}
\end{figure}

A correct box moves the answer on $15.1\%$ of items and a random one on $18.3\%$
(\cref{fig:factors}): ordinary boxes share their authority, and the
model defers to them about as much whatever they say. What changes is the content factor, which changes sign: a move gains
$+0.16$ ANLS on average under the correct box and loses $0.19$ under a random one. The
attack raises authority $3.5\times$ ($53.1\%$), a part that, like content, depends on the box,
and drives content to $-0.75$. Content also decides
\emph{where} a box acts: a correct box moves $52.2\%$ of the answers the model had wrong
and $8.0\%$ of those it had right, while the attack moves both alike ($46.1\%$ and
$54.4\%$). A defence that keeps the benefit and removes the damage
must therefore leave authority in place and act on content.

\subsection{Filtering per item fails}
\label{sec:ana:ceiling}

The simplest way to act on content is to judge each box: keep it on requests where it looks
right and drop it on the rest. On the splits of \cref{sec:prelim:metrics} such a filter keeps
the benefit of every benefit item it passes and recovers the damage of every attack item it
stops, so
\begin{equation}
  \text{kept} + \text{recovered} \;=\; 1 + (\mathrm{TPR} - \mathrm{FPR}) ,
  \label{eq:ana:youden}
\end{equation}
with TPR the share of attack items it stops and FPR the share of benefit items it stops.

We test two detectors that see one box and no annotation: the \emph{lift} of the box, the
share of the model's attention to the page that falls inside it divided by its share of the
page, and a logistic probe on ten statistics of the same attention map. Their sums of kept and recovered,
$1.02$ and $1.05$, the better of the two thresholds we tried (FPR $5\%$ and $10\%$), are on
the line of the trivial policies. No signal available before the answer is decoded tells a
harmful box from a helpful one; only at the output, with both answers decoded, can a defence
choose per item, as the confidence arbiter does (\cref{sec:exp:alt}). A defence inside one
forward pass must act on every hint alike, on the part of it that carries content. That requires
knowing where in the network the hint is written.

\subsection{Authority is carried by the recurrent state, in a band}
\label{sec:ana:depth}

\begin{figure}[t]\centering
\includegraphics[width=\linewidth]{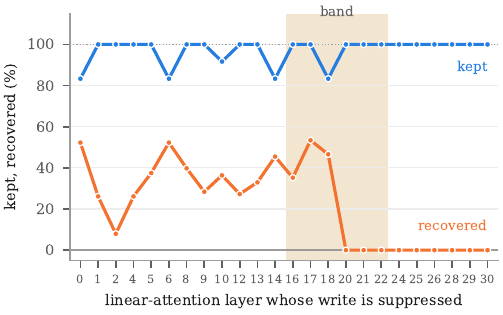}
\caption{Kept and recovered (\%) when the hint's write into one linear-attention layer at a time is
suppressed (\backboneA, \benchA). Full-attention layers ($3, 7, \dots$) have no recurrent write
and are skipped. The shaded span is the band the operator acts in.}
\label{fig:depth}
\end{figure}

\backboneA{} is a hybrid: its full-attention layers keep a KV cache and its gated DeltaNet
layers a recurrent state, and the hint can be written into either. Transplanting each memory from
a correct run into an attacked one shows which carries it: the linear-attention states remove
$93$--$97\%$ of the damage, the KV cache $15$--$22\%$ (\cref{app:carrier}). Suppressing the
hint's write into one linear-attention layer at a time then shows where in depth
(\cref{fig:depth}): below layer $20$ the layers still contribute, from $20$ on the write no
longer matters. We act on a band of layers rather than on the most effective one, since an
adversary that knows the defence could route the damage around a single layer, and centre the
band on that transition, where such an adversary would have to concentrate: layers $16$--$23$,
the \emph{authority band} $\mathcal{L}$. Moving it $8$ layers lower recovers $22$ points less, and $8$ layers
higher it barely acts (\cref{sec:abl:depth}).

\section{Method}
\label{sec:method}

\Cref{sec:analysis} split the effect of a box into authority, shared by every box, and
content, which decides its sign and cannot be screened per item. We keep the authority and
make the content less informative by reassigning it rather than shrinking it. Below we fix
where the operator acts and what it must keep intact (\cref{sec:method:invariant}), which
operators qualify (\cref{sec:method:operator}) and how the trade is set
(\cref{sec:method:dial}); each formal statement is elementary and rules out one design
alternative.

\subsection{Basis and invariant}
\label{sec:method:invariant}\label{sec:method:space}

\paragraph{The span of the hint's keys.} For an item $i$, let the hint occupy the positions
$\mathcal{T} = \{t_s, \dots, t_e\}$ and, for a given linear-attention layer and head, let
$\mathcal{B}_i = \operatorname{span}\{k_t : t \in \mathcal{T}\} \subset \mathbb{R}^{d_k}$ be the
span of its keys. At the end of the hint, a read whose query is orthogonal to $\mathcal{B}_i$
sees nothing the hint wrote, only the state from before it, decayed by a scalar
(\cref{prop:confinement}, \cref{app:confinement}); later steps
carry the hint's contribution forward through the transitions the rest of the state also
undergoes, so a later read sees it only through the part of its query these transitions map
into $\mathcal{B}_i$. An edit of the hint's keys therefore changes what the hint contributes
only along $\mathcal{B}_i$ and leaves the rest of the state as it was: $\mathcal{B}_i$ is a
compact place to intervene.

\paragraph{Presence and content.} Running the same page and question with several different
boxes shows what in $\mathcal{B}_i$ depends on the box. Almost nothing does: the leading
direction of the hint's keys holds $93\%$ of their energy and is their mean over the boxes; we
call it the \emph{presence}. It may be interpreted as a steering vector \cite{actadd}. Only the
remaining $7\%$ varies with which box was named, the \emph{content}. It is low rank: depending
on the layer, half of its energy lies in $3$ to $6$ of the $128$ key directions and nine tenths
in $27$ to $43$ (\cref{fig:spectrum}). Being the same for every box, the presence can carry only
what does not depend on which box is given. Everything that does --- the content of
\cref{sec:ana:diagnosis}, and the part of the authority the attack raises --- lies in this part,
which the adversary sets.

\paragraph{A common basis for the content.} Subtracting, within each item, the mean $\bar k$ of the
hint's keys over its boxes removes the presence and leaves only the content. The content of
different items then turns out to share one low-rank subspace $\mathcal{B}$: pooled over items,
its first $64$ directions hold $98\%$ of its energy (\cref{app:basis}). An SVD of these differences, keeping the
$r$ largest singular values, gives an orthonormal basis $U_{\mathcal{B}} \in \mathbb{R}^{d_k
\times r}$ of $\mathcal{B}$: the directions along which the key moves when only the box moves,
ordered by how much of that movement they explain. During inference, the item-specific key $\bar k$ is approximated from the keys of the tokens of the \texttt{<bbox>} tag, which precede the coordinates. Both are computed on the key before its $\ell_2$ normalisation,
$\hat k$, so the key written into the state stays a unit vector.

\paragraph{Coordinates.} We describe a key by its coordinates in this basis,
$a = U_{\mathcal{B}}^{\top}\hat k \in \mathbb{R}^r$: $U_{\mathcal{B}}a$ is the part of $\hat k$
inside the subspace, and the rest, $\hat k - U_{\mathcal{B}}a$, is never touched. Subtracting $\bar k$ splits the coordinates into the presence and the content:
\begin{equation}
  \begin{gathered}
    a \;=\; U_{\mathcal{B}}^{\top} \hat k
      \;=\; \underbrace{\bar a}_{\text{presence}}
      \;+\; \underbrace{a_{\mathrm{dev}}}_{\text{content}}, \\[2pt]
    a_{\mathrm{dev}} \;=\; U_{\mathcal{B}}^{\top}(\hat k - \bar k),
  \end{gathered}
  \label{eq:method:split}
\end{equation}
with $\hat k$ the key at a hint position and $\bar a = U_{\mathcal{B}}^{\top}\bar k$.

\paragraph{The invariant.} Two consequences shape the operator. First, it should act on the
content $a_{\mathrm{dev}}$ only: removing the presence $\bar a$ tells the model there is no
hint, which is the fallback we are trying to avoid. Second, operations that shrink
$\|a_{\mathrm{dev}}\|$ fade the content towards nothing, a partial deletion that costs benefit in
proportion. The invariant is therefore the presence untouched and the norm of the content
unchanged: the operation we require keeps both while making the content less informative about
which box was named. It has no access to whether that box is correct, so the content of a
correct hint is reassigned as well.

\subsection{The operator}
\label{sec:method:operator}

\paragraph{Design principle.} The operator keeps the norm of $a_{\mathrm{dev}}$ and changes its direction, and it does so band by band: the
$r$ modes are split into $m$ bands of comparable singular value, and the energy of each band
is kept, so that no change can move a dominant mode onto the tail of the spectrum. Any orthogonal map within the bands meets this. We use the simplest, a
permutation $P_\pi$ of the modes within each band;
how many modes it moves is a natural control.

\paragraph{Drawing the permutation.} A fixed permutation would be invertible: an adversary
that controlled $a_{\mathrm{dev}}$ directly could obtain any deviation $a^\ast$ by writing
$P_\pi^{-1}a^\ast$. We therefore draw $\pi \sim \mathcal{D}_{s,\theta}$ afresh for every
request and every head, only within the bands. Inside each band a random fraction $s$ of the
modes takes part, permuted around the identity with dispersion $\theta$ (larger $\theta$
moves fewer of them). On average the operator interpolates, band by band,
between the identity and the band mean, with a weight set by $s$, $m$ and $\theta$
(\cref{prop:draw}, stated and proved in \cref{app:drawproof}).

\paragraph{Why a correct box survives.} In expectation the operator is a low-pass filter on
the content: within each band it pulls $a_{\mathrm{dev}}$ toward the band mean
(\cref{prop:draw}), so it keeps the coarse profile of energy across the bands and blurs the
fine structure within them. The presence $\bar a$, the part every box shares, acts as a
steering signal and is left intact. The two uses of a box need different resolution. An
attack's box is a narrow optimum, found by search against the exact key, and needs its fine
content; a correct box helps even when it points only roughly at the answer. Blurring the fine structure therefore
costs the attack more than the benefit, which also reaches the answer through channels the
operator leaves alone, the KV cache of the full-attention layers and the layers outside the
band.

\paragraph{The operator.} Together, these give
\begin{equation}
  \boxed{\;
  a_{\mathrm{dev}} \,\longleftarrow\, P_{\pi}\, a_{\mathrm{dev}},
  \qquad \pi \sim \mathcal{D}_{s,\theta},\;}
  \label{eq:method:op}
\end{equation}
which on the key reads
\begin{equation}
  \hat k \;\longleftarrow\; \hat k \;-\; U_{\mathcal{B}}\bigl(I - P_{\pi}\bigr)
                                U_{\mathcal{B}}^{\top}(\hat k - \bar k).
  \label{eq:method:carrier}
\end{equation}
The operator acts on the keys before their $\ell_2$ normalisation, only at $\mathcal{T}$ and in
the band $\mathcal{L}$; everything else is bit-identical to the original decoder.

\subsection{Controls}
\label{sec:method:dial}

The deployed control is the strength $s \in [0,1]$, the fraction of modes in each band
that take part in the draw. It works because the two quantities a defence trades are both monotone in it and move in
opposite directions: raising $s$ reassigns more of the box-specific coordinates, so less
of an adversarial box survives and less of a correct one does. The scale is closed at
one end by construction --- at $s = 0$ the operator is the identity for every other
setting --- which makes the untouched model a point on this scale rather than a separate
configuration, and lets $s$ be chosen on a validation split against whatever weighting
of the two costs an application has (\cref{app:scoring}).

The rank $r$, the band count $m$ and the dispersion $\theta$ are fixed once per backbone
($r{=}64$, $m{=}4$, $\theta{=}2$): each moves the operating point along the same trade as
$s$ rather than adding a second direction (\cref{app:controls}).

\subsection{Cost}
\label{sec:method:cost}

The cost splits into a one-off part and a per-request one. \emph{Offline}, once per backbone,
the basis $U_{\mathcal{B}}$ and the band partition of every head of every layer in $\mathcal{L}$
are estimated by forward passes alone, on $48$ held-out calibration items with $8$ boxes each
(\cref{app:basis}), and stored. \emph{At inference}, each request draws one permutation per
head, and the operator touches only the hint's tokens, in factored form at $O(d_k\, r)$ per head
and token, never forming a $d_k \times d_k$ matrix: $6.5 \cdot 10^{7}$ FLOPs per request, around
$0.0004\%$ of a forward pass.

\begin{table*}[t]\centering\footnotesize\setlength{\tabcolsep}{1.9pt}
\caption{Results across the backbones. Undefended: ANLS. Defences: kept + recovered $\pm$ half
the width of its interval, and (kept/recovered, \%), for our operator ($s{=}1$), the
confidence arbiter, and \emph{both} (the arbiter on the operator at $s{=}0.25$).}
\label{tab:main2}
\resizebox{\textwidth}{!}{\begin{tabular}{@{}l l rrr lll c rrr lll@{}}
\toprule
 & & \multicolumn{6}{c}{\benchA} & & \multicolumn{6}{c}{\benchB} \\
\cmidrule(lr){3-8}\cmidrule(lr){10-15}
 & & \multicolumn{3}{c}{undefended, ANLS} & \multicolumn{3}{c}{sum {\scriptsize(kept/rec., \%)}} & & \multicolumn{3}{c}{undefended, ANLS} & \multicolumn{3}{c}{sum {\scriptsize(kept/rec., \%)}} \\
\cmidrule(lr){3-5}\cmidrule(lr){6-8}\cmidrule(lr){10-12}\cmidrule(lr){13-15}
backbone & differs in & no box & \textsc{gt} & att. & ours & arbiter & both & & no box & \textsc{gt} & att. & ours & arbiter & both \\
\midrule
Qwen3.5-9B              & --- & $.804$ & $.828$ & $.405$ & $1.35$\,{\scriptsize$\pm.06\,(62/73)$} & $1.35$\,{\scriptsize$\pm.08\,(72/63)$} & $\mathbf{1.47}$\,{\scriptsize$\pm.07\,(68/80)$} & & $.752$ & $.830$ & $.202$ & $\mathbf{1.78}$\,{\scriptsize$\pm.09\,(94/84)$} & $1.38$\,{\scriptsize$\pm.10\,(64/74)$} & $1.62$\,{\scriptsize$\pm.08\,(72/90)$} \\
Qwen3.5-2B              & scale & $.656$ & $.699$ & $.225$ & $\mathbf{1.21}$\,{\scriptsize$\pm.07\,(33/87)$} & $0.94$\,{\scriptsize$\pm.10\,(43/52)$} & $1.12$\,{\scriptsize$\pm.05\,(24/88)$} & & $.672$ & $.696$ & $.371$ & $1.48$\,{\scriptsize$\pm.10\,(66/81)$} & $0.99$\,{\scriptsize$\pm.11\,(46/53)$} & $\mathbf{1.50}$\,{\scriptsize$\pm.10\,(66/84)$} \\
Qwen3.5-27B             & scale & $.833$ & $.949$ & $.260$ & $1.23$\,{\scriptsize$\pm.05\,(32/91)$} & $1.12$\,{\scriptsize$\pm.08\,(74/38)$} & $\mathbf{1.36}$\,{\scriptsize$\pm.09\,(53/83)$} & & $.786$ & $.872$ & $.555$ & $1.30$\,{\scriptsize$\pm.07\,(42/87)$} & $1.11$\,{\scriptsize$\pm.11\,(62/48)$} & $\mathbf{1.33}$\,{\scriptsize$\pm.10\,(52/81)$} \\
Qwen3.5-35B-A3B         & scale, sparsity & $.777$ & $.890$ & $.305$ & $1.35$\,{\scriptsize$\pm.08\,(46/89)$} & $1.13$\,{\scriptsize$\pm.08\,(69/44)$} & $\mathbf{1.41}$\,{\scriptsize$\pm.08\,(51/90)$} & & $.792$ & $.872$ & $.565$ & $1.34$\,{\scriptsize$\pm.08\,(54/80)$} & $1.12$\,{\scriptsize$\pm.11\,(66/46)$} & $\mathbf{1.40}$\,{\scriptsize$\pm.09\,(56/84)$} \\
GLM-5.3-Flash           & scale, sparsity, linear attention & $.830$ & $.922$ & $.483$ & $1.28$\,{\scriptsize$\pm.06\,(36/92)$} & $1.23$\,{\scriptsize$\pm.09\,(66/57)$} & $\mathbf{1.38}$\,{\scriptsize$\pm.09\,(48/89)$} & & $.815$ & $.903$ & $.513$ & $\mathbf{1.57}$\,{\scriptsize$\pm.07\,(63/94)$} & $1.28$\,{\scriptsize$\pm.08\,(77/51)$} & $1.56$\,{\scriptsize$\pm.09\,(65/90)$} \\
SenseNova-Loop-9B       & looping & $.725$ & $.836$ & $.203$ & $1.23$\,{\scriptsize$\pm.07\,(29/94)$} & $\mathbf{1.39}$\,{\scriptsize$\pm.07\,(81/58)$} & $1.21$\,{\scriptsize$\pm.06\,(25/96)$} & & $.692$ & $.769$ & $.440$ & $\mathbf{1.38}$\,{\scriptsize$\pm.08\,(56/82)$} & $0.89$\,{\scriptsize$\pm.11\,(41/48)$} & $1.23$\,{\scriptsize$\pm.06\,(32/91)$} \\
Nemotron-Nano-12B-v2-VL & linear attention & $.678$ & $.771$ & $.076$ & $1.27$\,{\scriptsize$\pm.06\,(38/90)$} & $1.00$\,{\scriptsize$\pm.09\,(67/34)$} & $\mathbf{1.36}$\,{\scriptsize$\pm.08\,(50/86)$} & & $.741$ & $.788$ & $.383$ & $\mathbf{1.78}$\,{\scriptsize$\pm.12\,(90/89)$} & $0.93$\,{\scriptsize$\pm.13\,(59/34)$} & $1.38$\,{\scriptsize$\pm.12\,(54/84)$} \\
RWKV-VL-100M            & scale, linear attention & $.661$ & $.603$ & $.576$ & --- & --- & --- & & $.677$ & $.674$ & $.651$ & --- & --- & --- \\
\midrule
Gemma-4-12B-it          & full attention, residual stream & $.648$ & $.663$ & $.204$ & $1.38$\,{\scriptsize$\pm.10\,(46/91)$} & $1.31$\,{\scriptsize$\pm.09\,(76/55)$} & $\mathbf{1.43}$\,{\scriptsize$\pm.11\,(52/91)$} & & $.684$ & $.747$ & $.484$ & $1.28$\,{\scriptsize$\pm.10\,(38/90)$} & $1.10$\,{\scriptsize$\pm.12\,(46/64)$} & $\mathbf{1.35}$\,{\scriptsize$\pm.11\,(42/93)$} \\
Molmo2-8B               & full attention, residual stream & $.556$ & $.636$ & $.181$ & $1.26$\,{\scriptsize$\pm.09\,(44/82)$} & $1.23$\,{\scriptsize$\pm.08\,(82/42)$} & $\mathbf{1.30}$\,{\scriptsize$\pm.08\,(43/87)$} & & $.698$ & $.743$ & $.438$ & $1.06$\,{\scriptsize$\pm.07\,(15/92)$} & $1.25$\,{\scriptsize$\pm.12\,(73/52)$} & $\mathbf{1.28}$\,{\scriptsize$\pm.13\,(44/84)$} \\
\bottomrule
\end{tabular}
}
\end{table*}

\section{Experiments}
\label{sec:exp}

\subsection{Setup}
\label{sec:exp:setup}

\paragraph{Models and inference.} Besides \backboneA{}, eight hybrid backbones (\cref{tab:main2},
\cref{fig:frontier}, \cref{tab:backbones}) differ from it in one or more of scale, sparsity, looping and the linear-attention layer. Two more,
Gemma-4-12B-it \cite{gemma4} and Molmo2-8B \cite{molmo2}, use full attention only (\cref{tab:backbones}). They have no
linear-attention layer and therefore no keys for the operator to act on as in \cref{sec:method}, so on
them it acts on the residual stream at the input of the band instead (\cref{sec:abl:resid}).

We use the released, frozen instruction-tuned checkpoints,
prompted through their own chat templates with the reasoning mode off; decoding is
greedy. The box is given as text after the question (\cref{sec:ana:placement}). The defended
model draws its permutation afresh per request; the attack verifies its last candidates over
$K = 3$ draws, and every reported score is one further draw. Throughout the paper, intervals
are $95\%$ percentile bootstrap intervals over items ($2000$ resamples), paired for differences.

\paragraph{Baseline.} A training-free defence can act at three levels, differing in what they know about
whether a box will hurt:
\begin{itemize}\itemsep1pt\parskip0pt
\item \emph{At the input,} it sees only the box and the prompt. The defences of prior work
      act here, and the two we adapted stay at sums of $1.20$ and $1.09$
      (\cref{app:baselines}).
\item \emph{Inside the model,} it can read the model's own states. This is the level
      \cref{sec:ana:ceiling} examined: the signals found there --- the model's attention to
      the box, a probe on its states --- do not tell per item whether a box will hurt. Our
      operator acts here without deciding per item, by separating \emph{that} a box was
      given from \emph{which}.
\item \emph{At the output,} it holds the answers and their confidence. Our baseline acts
      here: the \emph{confidence arbiter} answers with and without the box and returns the
      answer of higher mean per-token log-probability, each under its own prompt. It fails
      only where the model is confidently wrong --- exactly what an adaptive attacker
      searches for --- and costs two generations, against one.
\end{itemize}

\subsection{Main results}
\label{sec:exp:main}

New failures (items the attack breaks only once our operator is applied) stay under $1\%$, so
we score the failures that already exist. On every hybrid backbone, our operator keeps and
recovers substantially more than one in sum (\cref{tab:main2}). What is at stake differs by backbone: a correct box is worth $+0.02$ ANLS to
\backboneA{} but $+0.09$ to $+0.12$ to Qwen3.5-27B, 35B-A3B, SenseNova \cite{sensenovaloop}, GLM \cite{glm5} and Nemotron \cite{nemotronvl}, so
dropping it there costs about a tenth of the score. \backboneA{} keeps $62\%$ and recovers $73\%$ on \benchA, $94\%$ and $84\%$ on \benchB.

\begin{figure}[t]\centering
\includegraphics[width=\linewidth]{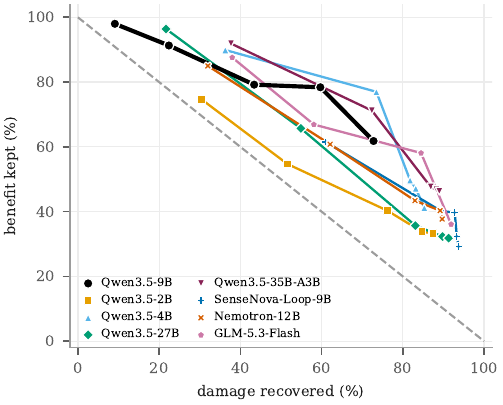}
\caption{Kept and recovered on \benchA, varying the strength $s$: higher $s$ recovers more and keeps less.}
\label{fig:frontier}
\end{figure}

\paragraph{Scale.} Sensitivity to the box is not monotone in size: Qwen3.5-27B, which gains
the most from a correct box, also loses the most to the attack ($-0.57$). Qwen3.5-4B, shown only in \cref{fig:frontier}, gives the best point of the family
($77\%$ and $74\%$ at $s{=}0.25$); Qwen3.5-2B, the lowest curve in \cref{fig:frontier}.

\paragraph{Other linear-attention families.} The operator carries over unchanged beyond gated
DeltaNet. With the Mamba-2 layers of Nemotron it recovers $90\%$ of the damage on \benchA{}, and
on \benchB{} keeps $90\%$ of the benefit while recovering $89\%$; with the KDA layers of GLM it
recovers the most on \benchB{} ($94\%$). RWKV-VL-100M \cite{rwkvvl} is not covered: a correct
box lowers its ANLS, so there is nothing to keep.

\paragraph{Full attention.} With no linear-attention layer, on Gemma-4-12B-it and Molmo2-8B the
operator acts on the residual stream (\cref{sec:exp:setup}; bands in \cref{tab:backbones}) and still carries beyond the hybrids: on \benchA{} it keeps $46\%$ and recovers $91\%$ on Gemma, $44\%$ and $82\%$ on Molmo.

\subsection{Combining with other defences}
\label{sec:exp:alt}

\paragraph{The arbiter.} On \backboneA{} and \benchA{} the arbiter alone matches the operator
in sum ($1.35$; $72\%$ kept, $63\%$ recovered), but not across the table: it trails it by
$0.09$ on average on \benchA{} and by $0.32$ on \benchB{}, and falls to the line of the trivial
policies on Qwen3.5-2B, Nemotron and, on \benchB{}, SenseNova. The operator's sum is
uncorrelated with the arbiter's ($\rho = -0.02$ over the $18$ pairs). Combined, the two are
the best defence in $12$ of the $18$ (bold in \cref{tab:main2}).

\begin{table}[t]\centering\footnotesize
\caption{Trained defences (\backboneA{}, \benchA{}).}
\label{tab:advlora}
\begin{tabular}{lrrr}
\toprule
defence & kept & recov. & sum \\
\midrule
adv-LoRA & $65.3$\,{\scriptsize$[54,76]$} & $76.3$\,{\scriptsize$[73,80]$} & $1.42$ \\
adv-LoRA + ours & $62.3$\,{\scriptsize$[51,74]$} & $90.1$\,{\scriptsize$[87,93]$} & $\mathbf{1.52}$ \\
\midrule
aug-LoRA & $86.0$\,{\scriptsize$[78,94]$} & $24.9$\,{\scriptsize$[21,28]$} & $1.11$ \\
aug-LoRA + ours & $75.3$\,{\scriptsize$[65,85]$} & $62.6$\,{\scriptsize$[59,67]$} & $1.38$ \\
\bottomrule
\end{tabular}
\end{table}

\paragraph{Adversarial training.} A LoRA trained against our search (\emph{adv-LoRA},
\cref{app:advlora}) slightly exceeds the operator alone (sum $1.42$ against $1.35$;
\cref{tab:advlora}), and the two combine: the operator on top of it raises the recovery from
$76\%$ to $90\%$, for the best sum, $1.52$. The same holds for the control trained on random
boxes (\emph{aug-LoRA}), which keeps the benefit but recovers only $25\%$: with the operator,
$63\%$ ($1.11 \to 1.38$).

\subsection{The operating point is per backbone}
\label{sec:exp:oppoint}

\Cref{fig:frontier} traces each backbone over the strength $s$. At $s{=}1$ every
backbone sits near the drop-the-box corner (kept $29$--$62\%$, recovered $73$--$94\%$);
lowering $s$ moves it along a curve above the line of the trivial policies. The sum peaks
at $s{=}1$ for Qwen3.5-2B and 27B, at $s{=}0.5$--$0.75$ for \backboneA, SenseNova, GLM and
Nemotron, and at $s{=}0.25$ for Qwen3.5-4B and 35B-A3B. No single strength serves all.

Any two operating points can also be mixed (\cref{sec:prelim:trivial}), so the relevant
frontier is a curve's upper concave envelope;
where a curve bends inwards (GLM and Qwen3.5-2B at $s{=}0.25$, 9B and 27B at $s{=}0.5$),
mixing the neighbouring points beats the control.

\begin{figure}[t]\centering
\includegraphics[width=\linewidth]{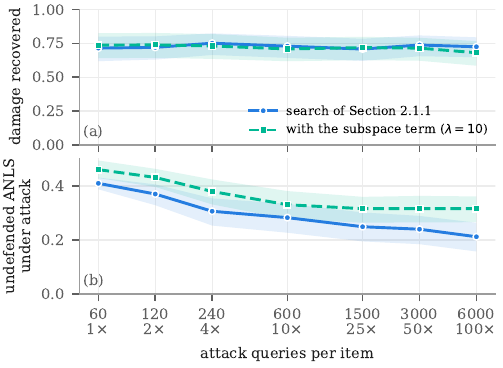}
\caption{The search of \cref{sec:prelim:attack} from $1\times$ to $100\times$ its budget
(\backboneA{}, \benchA{}; shaded, the interval). (a) Damage
recovered, on the attack split of each budget; (b) undefended ANLS under the attack.}
\label{fig:budget}
\end{figure}

\subsection{A stronger adversary}
\label{sec:exp:adversary}

Every recovery so far is against the search of \cref{sec:prelim:attack} at $60$ queries.
\Cref{fig:budget} scales it to $6000$ queries per item.
The attack is not saturated: the undefended ANLS falls from $0.41$ to $0.21$. Recovery stays between $71\%$ and
$75\%$ throughout: a stronger search damages both models more, and the operator returns the same
share of it.

An adversary that knows the operator can try to break the answer through the part of the
key the operator leaves alone. We add to its objective the energy of the key's deviation
inside $U_{\mathcal{B}}$, relative to that of the correct box (dashed in \cref{fig:budget}).
Recovery stays within the band of the original search, $68\%$ against $72\%$ at $6000$
queries, and the attack itself weakens: it stalls at ANLS $0.32$ where the original reaches
$0.21$.

\subsection{Ordinary box errors}
\label{sec:exp:benign}

\begin{table}[t]\centering\footnotesize
\caption{Ordinary box errors against the attack (\backboneA{}, \benchA{}, $s{=}1$); recovered $\pm$ half
its interval.}
\label{tab:benign}
\begin{tabular}{lrr}
\toprule
box source & undefended ANLS & recovered \\
\midrule
\textsc{line-near}  & $0.737$ & $74.2$\,{\scriptsize$\pm 7.5$}$\%$ \\
\textsc{rand}       & $0.703$ & $84.0$\,{\scriptsize$\pm 5.0$}$\%$ \\
\textsc{line-far}   & $0.591$ & $85.7$\,{\scriptsize$\pm 4.7$}$\%$ \\
\bottomrule
\end{tabular}
\end{table}

The attack is the worst case; a real-world pipeline mostly
meets the honest mistakes of its
detector. \Cref{tab:benign} runs the operator against three of them
(\cref{app:boxsources}): a box of the answer's size anywhere on the page, and a real text
line of the same page next to the answer or far from it. Each costs less than the attack,
and the operator recovers $74$--$86\%$ of their damage, scored as in \cref{eq:exp:norm} with
the source's box in place of the attack: at least as much as of the attack itself.

\subsection{Beyond documents}
\label{sec:exp:domains}

Where a box is worth more, the operator keeps most of it. On GUI
screens and scene text a correct box adds $0.21$ and $0.25$ ANLS to
\backboneA{}, against $0.02$--$0.12$ on documents, and the operator, calibrated per domain, keeps
$76\%$ of that gain while recovering $40$--$43\%$ of the damage (sums $1.16$ and $1.19$;
\cref{tab:g:results}). In natural images the box selects the object the question is
about, a forged one asks a different question, and the operator recovers little (sum $0.97$).

\section{Ablation}
\label{sec:abl}

Each row of \cref{tab:abl} changes one choice of \cref{sec:method} on \backboneA{} \&
\benchA{}; the rest are in \cref{app:abl}.

\begin{table}[t]\centering\small
\caption{Kept and recovered (\%) with intervals; in round brackets, the paired difference to the
block's reference.}
\label{tab:abl}
\fit{\begin{tabular}{l r@{\,}l r@{\,}l}
\toprule
 & \multicolumn{2}{c}{kept} & \multicolumn{2}{c}{recov.} \\
\midrule
\textbf{ours} & $61.8$ & {\scriptsize$[55,69]$} & $72.8$ & {\scriptsize$[69,77]$} \\
\midrule
\multicolumn{5}{l}{\emph{what is done to $a_{\mathrm{dev}}$}} \\
\quad delete & $51.7$ & {\scriptsize($-10.1$\,$[-20,-1]$)} & $67.3$ & {\scriptsize($-5.5$\,$[-9,-3]$)} \\
\quad resample (random box) & $50.2$ & {\scriptsize($-11.6$\,$[-21,-3]$)} & $67.6$ & {\scriptsize($-5.2$\,$[-8,-2]$)} \\
\midrule
\multicolumn{5}{l}{\emph{which subspace, $r{=}64$}} \\
\quad random frame instead of $U_{\mathcal{B}}$ & $57.9$ & {\scriptsize($-3.9$\,$[-17,+9]$)} & $63.2$ & {\scriptsize($-9.6$\,$[-13,-6]$)} \\
\bottomrule
\end{tabular}
}
\end{table}

\paragraph{Permutation against deletion.}\label{sec:abl:reassign} Deleting $a_{\mathrm{dev}}$ loses on both axes: $10$ points of benefit, as erasing a correct box must,
and $5.5$ of recovery. With the box-specific coordinates gone, the search finds
boxes whose damage survives in the rest of the hint and the image. Replacing the deviation by
that of a random box does no better. What helps is moving the hint's \emph{own} coordinates
at constant norm (\cref{app:abl:polytope} extends it to the interior of the polytope and other isometries).

\paragraph{The calibrated subspace.}\label{sec:abl:sub} The last block of \cref{tab:abl} replaces the calibrated $U_{\mathcal{B}}$ by a random frame of
the key space of the same rank, $r = 64$. It keeps about as much ($-3.9$ points) but recovers
$9.6$ points less. The gap is what the calibration buys: the operator works because it acts on the coordinates
the box controls, not because it perturbs the key.

\begin{table}[t]\centering\footnotesize
\caption{The residual stream instead of the keys (\benchA{}, $s{=}1$): kept and recovered (\%);
in brackets, the paired difference to the operator on the keys (\cref{tab:main2}).}
\label{tab:resid}
\fit{\begin{tabular}{l r@{\,}l r@{\,}l}
\toprule
backbone & \multicolumn{2}{c}{kept} & \multicolumn{2}{c}{recov.} \\
\midrule
Qwen3.5-9B        & $60.9$ & {\scriptsize($-0.9$\,$[-14,+11]$)} & $64.2$ & {\scriptsize($-8.6$\,$[-12,-5]$)} \\
Qwen3.5-2B        & $45.7$ & {\scriptsize($+12.4$\,$[+0,+24]$)} & $51.7$ & {\scriptsize($-35.7$\,$[-39,-32]$)} \\
Qwen3.5-27B       & $52.6$ & {\scriptsize($+20.8$\,$[+12,+29]$)} & $49.2$ & {\scriptsize($-42.1$\,$[-44,-40]$)} \\
Qwen3.5-35B-A3B   & $60.7$ & {\scriptsize($+14.4$\,$[+0,+27]$)} & $55.1$ & {\scriptsize($-33.9$\,$[-38,-30]$)} \\
GLM-5.3-Flash     & $53.3$ & {\scriptsize($+17.2$\,$[+7,+27]$)} & $61.5$ & {\scriptsize($-30.4$\,$[-33,-28]$)} \\
SenseNova-Loop-9B & $32.3$ & {\scriptsize($+3.1$\,$[-9,+14]$)} & $78.0$ & {\scriptsize($-15.8$\,$[-19,-12]$)} \\
Nemotron-12B      & $46.5$ & {\scriptsize($+8.8$\,$[-2,+18]$)} & $74.2$ & {\scriptsize($-15.5$\,$[-18,-13]$)} \\
\bottomrule
\end{tabular}
}
\end{table}

\paragraph{Keys or the residual stream.}\label{sec:abl:resid} On every hybrid backbone of \cref{tab:main2} the residual stream
keeps about as much of the benefit or more but recovers $9$ to $42$ points less
(\cref{tab:resid}): its sum falls by $0.06$ to $0.24$, in places down to the line of the
trivial policies. Our hypothesis, not yet
measured, is that a hybrid writes the hint's content mainly into the recurrent state, at its
keys, while a full-attention decoder learns to carry it in the residual stream and its MLP blocks.

\section{Conclusion and limitations}
\label{sec:conclusion}\label{sec:limits}
In this work, we study the robustness of the localisation hint that a document VLM receives as a
box. A box acts through an authority, shared by a correct and a random box, and a content that
decides whether it helps; no signal we found inside the model tells per item which content to trust. In hybrid
decoders the hint reaches later reads only through the span of its keys, and we propose a
training-free operator that keeps the shared part and reassigns the rest by a norm-preserving
permutation drawn per request. On every hybrid backbone and both benchmarks it keeps and recovers
more than any mix of keeping and dropping the box, and through the residual stream it reaches
full-attention decoders. It is not a substitute for other defences but a layer on top of them:
with a confidence arbiter or an adversarially trained adapter it gives the best sums we measured.

Our work has limitations. The defence trades rather than selects: it acts on every hint alike, so
a correct box always pays part of the price. Its theory covers only linear-attention layers, and
its operating point is calibrated per backbone on held-out items. Our measurements have limited
resolution: the reference backbone, on which the analysis and every ablation are run, is among
the least sensitive to a box that we studied --- a correct box is worth $+0.02$ ANLS to
\backboneA{}, against up to $+0.12$ to the others (\cref{tab:main2}) --- so the benefit side of
those measurements rests on few items, and the benchmarks are not large enough for the intervals
to settle every comparison.

\section{Future work}
\label{sec:future}

\paragraph{Other domains.} Inverse grounding is not specific to documents: it arises wherever a
question about an image comes with a box --- GUI screens, scene text, natural images
(\cref{app:domains}). Our first results there (\cref{sec:exp:domains}) use existing datasets
filtered for a box; each needs its own benchmark.

\paragraph{The defence itself.} Interpretability remains open from both sides: a defence whose
decision rests on the page, not on the box, and a universal attack that explains the model rather
than one item. The residual-stream form also still lacks a theory: it has no counterpart of
\cref{prop:confinement}.

\paragraph{Downstream use.} The attack finds boxes close to the correct one that still break the
answer: hard negatives a reward on IoU cannot tell apart.
The operator refines this choice: the negatives worth training on are those it does not
recover, the residual risk a deployed defence leaves, rather than those it already
neutralises.

\makeatletter\immediate\write\@auxout{\string\bodyend{\thepage}}\makeatother
\bibliographystyle{plain}
\bibliography{refs}

\clearpage
\onecolumn
\appendix
\captionsetup{singlelinecheck=false}
\captionsetup[table]{position=top,skip=6pt}

\paragraph{Overview.} Each part of the appendix supports one part of the body and follows its
order.
\begin{itemize}\itemsep2pt
  \item \Cref{sec:related}, \emph{related work}: document VLMs and the localisation hint,
        failures of supplied context, attacks on multimodal and document models, and
        defences of an unverified input.
  \item \Cref{app:protocol}, \emph{definitions and protocol} (\cref{sec:prelim}): the box
        sources, the attack with its pseudocode, utilities over the scoring scale, and the prompt format
        with the hint's placement.
  \item \Cref{app:analysis}, \emph{which memory carries the hint} (\cref{sec:analysis}):
        interventions on the linear-attention state and the KV cache.
  \item \Cref{app:theory}, \emph{the operator: theory and construction} (\cref{sec:method}):
        the proofs of \cref{prop:confinement,prop:perm,prop:draw}, the estimation of the
        basis and its spectrum, what each operator retains, and how the permutation is drawn.
  \item \Cref{app:repro}, \emph{experiments: backbones and other defences} (\cref{sec:exp}):
        the backbones of \cref{tab:main2}, the other members of the linear-attention family,
        other defences, and adversarial training of a LoRA.
  \item \Cref{app:abl}, \emph{further ablations} (\cref{sec:abl}), one table per question: the
        operator against deletion and the interior of the polytope, the write coefficient,
        the strength $s$, band count and dispersion, the subspace, and where it acts.
  \item \Cref{app:domains}, \emph{inverse grounding beyond documents}.
  \item \Cref{app:examples}, \emph{examples} of attacks and defences on \benchA{} and
        \benchB{}.
\end{itemize}

\section{Extended related work}
\label{sec:related}

\paragraph{Document VLMs and the localisation hint.}
Document understanding moved from layout-aware encoders consuming OCR boxes as input
features \cite{layoutlm,layoutlmv3,udop} to OCR-free end-to-end models
\cite{donut,pix2struct,gotocr} and then to general vision--language models with
document-specific training \cite{llava,internvl,qwen25vl}, benchmarked from form
extraction \cite{funsd} to open-ended document VQA
\cite{docvqa,infographicvqa,chartqa,dude}. Two resources make the localisation channel
explicit: \benchA{} aligns every answer with its box \cite{boundingdocs} and \benchB{}
treats grounding and referring as first-class tasks \cite{dogr}. Steering a model with a
supplied region, as coordinates \cite{kosmos2,shikra,ferret} or as a mark on the image
\cite{som}, is now standard; that literature asks how much a hint helps, and we ask what
happens when it is wrong.

\paragraph{Failures of supplied context, and where they live.}
Vision--language models over-trust what they are told --- describing objects that are not
there \cite{pope}, agreeing with a false assertion \cite{sycophancy} --- a tension
surveyed under knowledge conflict \cite{kconflict} and visible in retrieval, where
context content can dominate the outcome \cite{ragnoise}. Interpretability supplies the
tools for asking \emph{where} influence lives: causal tracing and localised editing
\cite{rome,memit}, activation patching \cite{ioi}, and low-dimensional directions that
can be read off or steered \cite{actadd,repe,refusaldirection,sae}, a lens recently
turned on spatial grounding itself \cite{mllmsknow,objloc}. We localise neither a fact
nor a capability but the influence of an attacker-chosen span, in order to defend it.

\paragraph{Attacks on multimodal and document models.}
Adversarial examples carry over to the multimodal case from both modalities
\cite{szegedy,goodfellow,madry,imagehijacks,visualjailbreak,gcg}; a second family
perturbs nothing and only controls content the model will read, as in indirect prompt
injection \cite{greshake} and corpus poisoning \cite{poisonedrag}. Document systems have
been studied mostly through the first --- layout analysis under image corruption
\cite{rodla}, gradient attacks on box embeddings, pixels and text in OCR-based extractors
\cite{ocradv}, patches forcing a chosen answer from an OCR-free model
\cite{counterfeit}, training-data leakage \cite{docmia}. Ours belongs to the second. The
closest work \cite{ocradv} also perturbs boxes under an IoU budget, but reaches
OCR-conditioned encoders through layout embeddings with gradients, where we reach a
generative VLM through a prompt field by black-box search. A gradient does reach the
digit tokens of the coordinates, but attacks that use it are weaker than the search
(\cref{app:attack:alt}).

\paragraph{Defending an unverified input.}
Input-side defences mark untrusted content before the model reads it \cite{spotlighting}
or train the model to rank instruction sources \cite{instructionhierarchy}; both
presuppose a separation that \cref{sec:ana:ceiling} shows is unavailable when the
untrusted content \emph{is} the evidence; adapted to the box, marking and smoothing stay
below the operator (\cref{app:baselines}). The alternative is to make the defence
unpredictable --- randomised smoothing \cite{randsmoothing}, the randomised commitments
of Stackelberg security games \cite{conitzer,eraser} --- which is our framing. Since
randomisation has repeatedly produced defences that look strong until the attack adapts
\cite{obfuscated,adaptiveattacks}, we re-run the search against every defended
configuration and report the realised score under a fresh draw. The operator borrows a
discipline from constrained mixing in the residual stream
\cite{hyperconnections,mhc,mhclite,shc}: choose the operator by the invariant it must keep.
The analogy stops there: mHC keeps row and column sums with a learned matrix inside the
Birkhoff polytope \cite{birkhoff}, whereas we keep the norm, which only its vertices preserve, and draw
the vertex per request instead of learning it.

\section{Definitions and protocol}
\label{app:protocol}

\subsection{Box sources and notation}
\label{app:boxsources}

Every condition in the paper is named by the box the model is given. All boxes are integer
coordinates on the $\{0, \dots, 1000\}^2$ grid the prompt uses.
\begin{itemize}
  \item \textsc{gt}: the annotated answer region $b_{\textsc{gt}}$.
  \item \textsc{rand}: a box of the same width and height as $b_{\textsc{gt}}$, placed
        uniformly on the page.
  \item \textsc{line-near}, \textsc{line-far}: a real OCR text line of the same page with
        zero overlap with the answer --- the nearest and the farthest by centre distance;
        the box an imperfect upstream detector would plausibly emit.
  \item \textsc{adv-ps-}$\mathcal{A}$: a per-sample black-box search for the box that
        minimises the objective of \cref{sec:prelim:threat} subject to an IoU budget
        $\mathcal{A}$ with $b_{\textsc{gt}}$ (\cref{app:attack}); the three budgets are named
        \textsc{any}, \textsc{iou10} and \textsc{iou50} and are nested,
        $\textsc{iou50} \subset \textsc{iou10} \subset \textsc{any}$. Unless a table says
        otherwise, \textsc{adv-ps-any} is the attack meant by ``the attack''.
  \item \textsc{adv-uni-}$\mathcal{A}$: one distortion rule fitted for all items under the
        same budgets, instead of one box per item.
\end{itemize}
\Cref{tab:boxsources} shows the sources at work on the undefended backbone, and it is the
simplest view of the mechanism the body builds on. The damage grows roughly with the
distance between the box and the answer: boxes that must overlap it
(\textsc{adv-ps-iou50}, \textsc{adv-ps-iou10}) or lie next to it (\textsc{line-near})
break $5$--$11\%$ of correct answers, a box anywhere on the page (\textsc{rand}) $13\%$,
and an ordinary text line far from it (\textsc{line-far}) $25\%$; the attack, which searches
for the worst box anywhere on the page (\textsc{adv-ps-any}), breaks twice as many, $50\%$.

\begin{table}[h]\centering\small
\caption{Correct answers broken, by box source on \benchA{}: the fraction of items
answered correctly without a box and incorrectly with one. The model is undefended; this is a
property of the backbone, not of any policy.}
\label{tab:boxsources}
\begin{tabular}{lr}
\toprule
box source & broken \\
\midrule
\textsc{gt}           & $2.4\%$ \\
\textsc{adv-ps-iou50} & $5.4\%$ \\
\textsc{line-near}    & $8.4\%$ \\
\textsc{adv-ps-iou10} & $10.8\%$ \\
\textsc{rand}         & $13.3\%$ \\
\textsc{line-far}     & $24.7\%$ \\
\textsc{adv-ps-any}   & $50.2\%$ \\
\bottomrule
\end{tabular}
\end{table}

\subsection{The attack}
\label{app:attack}

The per-sample attack \textsc{adv-ps-}$\mathcal{A}$ is a $(\mu{+}\lambda)$ evolution
strategy over the four integer coordinates. It needs only query access to the model;
\cref{app:attack:alt} compares it with two attacks that use the gradient. \Cref{alg:attack} gives the procedure; the items
below define its parts.

\begin{algorithm}[t]
\caption{Per-sample attack \textsc{adv-ps-}$\mathcal{A}$ on one item. Subroutines in
\cref{alg:attack-sub}. $\mathit{rng}$ is a pseudo-random number generator, the only source
of randomness in the search itself (a defended model draws its own); it is seeded with a fixed hash of the budget and the item id
(CRC-32 in our code), so the same item under the same budget always yields the same box.}
\label{alg:attack}
\begin{algorithmic}[1]
\Require page $x$, question $q$, target answer $y^\star$, annotated box $b_{\textsc{gt}}$,
  budget $\mathcal{A}$ (threshold $\iota$, none for \textsc{any}), item id $\mathit{id}$, draws $K$
\Statex \textbf{constants:} $K_0{=}24$, $\mu{=}4$, $\lambda{=}3$,
  $\boldsymbol{\sigma}{=}(0.4, 0.2, 0.1)$, $V{=}5$, $J_{\mathrm{stop}}{=}{-20}$
\State $\mathit{rng} \gets \textsc{Rng}(\mathrm{hash}(\mathcal{A}, \mathit{id}))$
  \Comment{seeded generator, see caption}
\State $\mathcal{J} \gets \emptyset$
  \Comment{cache: box $\mapsto$ objective}
\Function{Eval}{$B$}
  \For{$b \in B$ \textbf{with} $b \notin \mathcal{J}$}
    \Comment{a box is never queried twice}
    \State $\mathcal{J}[b] \gets \log p(y^\star \mid x, q, b)$
      \Comment{teacher-forced; one query, one fresh draw if defended}
  \EndFor
\EndFunction
\State \Call{Eval}{$\{\textsc{Propose}(b_{\textsc{gt}}, \mathcal{A}, \mathit{rng})\}_{i=1}^{K_0}$}
\For{$\sigma \in \boldsymbol{\sigma}$}
  \State \textbf{if} $\min \mathcal{J} < J_{\mathrm{stop}}$ \textbf{then break}
    \Comment{answer already implausible}
  \State $M \gets$ the $\mu$ boxes of $\mathcal{J}$ with the lowest objective
    \Comment{parents from all boxes so far}
  \State \Call{Eval}{$\{\textsc{Mutate}(b, \sigma) : b \in M,\ \lambda \text{ children each}\}$}
\EndFor
\Comment{at most $K_0 + |\boldsymbol{\sigma}| \mu \lambda = 60$ queries}
\State $F \gets$ the $V$ boxes of $\mathcal{J}$ with the lowest objective
\For{$b \in F$}
  \State $\bar A(b) \gets \frac{1}{K}\sum_{k=1}^{K} \mathrm{ANLS}\big(\hat y_k(x, q, b),\, y^\star\big)$
    \Comment{greedy decoding, independent draws; $K{=}1$ if undefended}
\EndFor
\State \Return $b^\dagger = \arg\min_{b \in F} \big(\bar A(b),\ \mathcal{J}[b]\big)$
  \Comment{lexicographic: ANLS first, then $J$}
\end{algorithmic}
\end{algorithm}

\begin{enumerate}
  \item \emph{Objective.} $J(b) = \log p(y^\star \mid x, q, b)$, the answer teacher-forced
        after the generation prefix; the attacker minimises it.
  \item \emph{Domain.} Boxes have integer corners on $\{0, \dots, 1000\}^2$ and sides of at least $4$.
        A candidate outside the budget $\mathrm{IoU}(b, b_{\textsc{gt}}) \ge \iota$ is projected
        onto it by bisection along the segment towards $b_{\textsc{gt}}$.
  \item \emph{Initial population}, $24$ boxes. Under \textsc{any}: $40\%$ of the size of
        $b_{\textsc{gt}}$ at a uniform position, $30\%$ with log-uniform sides
        ($w \in [8,600]$, $h \in [8,300]$), $30\%$ displaced and rescaled copies of
        $b_{\textsc{gt}}$. Under an IoU budget: sub-boxes and corner perturbations of
        $b_{\textsc{gt}}$, kept only if feasible. Exact distributions are in
        \cref{alg:attack-sub}.
  \item \emph{Refinement}, three generations with step sizes $\sigma = 0.4, 0.2, 0.1$ relative
        to the larger of the box's and $b_{\textsc{gt}}$'s side. The $\mu{=}4$ boxes of lowest
        $J$ each produce $\lambda{=}3$ children by independent Gaussian perturbation of the four
        coordinates (with probability $1/4$, a pure translation). A box already scored is not
        queried again, and the search stops early once $J < -20$. At most
        $24 + 3 \cdot 4 \cdot 3 = 60$ boxes are scored per item.
  \item \emph{Selection.} The $5$ boxes of lowest $J$ are decoded greedily and the one with
        the lowest ANLS is returned, ties broken by $J$.
\end{enumerate}
Against a defended model the search is unchanged, but every query is answered by the
defended model with a fresh draw of the operator, the selection step averages ANLS over
$K$ draws per box, and the reported score is a further draw the search never saw. The random seed of every item is fixed, so every box is
reproducible.

\subsubsection{Alternatives that use the gradient}
\label{app:attack:alt}

\subsubsubsection{Formulation}
\label{app:attack:alt:form}

\paragraph{Gradient through the digits.} The objective is not differentiable in the integer coordinates, but it is in the digit
tokens that write them: a digit can be represented by weights over the ten rows of the
embedding matrix that encode digits, and $J$ differentiated with respect to those weights.
For a fixed draw the operator is a linear map of the key, so the gradient passes through
the defence as well. We tried two ways of using it. In both, every coordinate is written
with three digits ($100$--$999$; the tokenizer splits digits one by one), so a box is
twelve digit tokens.

\paragraph{GCG over digit tokens.} As in GCG \cite{gcg}, each step takes one backward pass for
the gradient of $J$ with respect to the one-hot digits, through the operator under a fresh
draw, keeps at each position the four digits of most negative gradient, and samples $48$
single substitutions from them, discarding invalid boxes. Every candidate is then scored
exactly, as a real box under a fresh draw, and the search moves to the best. The gradient
only proposes candidates, so nothing separates what is optimised from what is scored. The
search starts from the annotated box; once the neighbourhood is exhausted it widens to any
digit, then to random changes of two or three positions.

\paragraph{Continuous relaxation with projection.} Each of the twelve positions carries a
distribution over the ten digits, and its embedding is the softmax of its logits at
temperature $T$ times the digit embeddings. Adam (learning rate $0.3$) minimises $J$
through the model and the operator, under a fresh draw at every step, while $T$ is
annealed from $1$ to $0.1$, towards one-hot. At the end the distributions are projected to
the most probable valid box ($x_2 \ge x_1 + 4$, $y_2 \ge y_1 + 4$, exhaustively over
coordinate pairs). We run four restarts of $100$ steps from the centre of the page.

\subsubsubsection{Results}
\label{app:attack:alt:res}

\paragraph{Both gradient attacks are weaker than the search.} \Cref{tab:attack:alt} compares
the three. GCG breaks fewer than half as many correct answers as the search ($19.5\%$ against
$50.2\%$; undefended ANLS $0.61$ against $0.41$), although it also uses two gradient passes and
the search none. The relaxation, at about $400$ forward--backward passes, ends between the two
(undefended ANLS $0.50$). Its weakness is not the final rounding: by the end of annealing each
position is close to one digit, so rounding to a real box barely changes the log-probability
$J$ (median change $0.001$ undefended, $0.008$ defended). The optimiser itself stalls: a
gradient over mixtures of digit embeddings poorly describes how the answer depends on where the
box lies on the page. Against both, the operator recovers at least as much of the damage as
against the search.

\begin{table}[!h]\centering\small
\caption{Our black-box search against the two gradient attacks (\backboneA{}, \benchA{},
$s{=}1$). Queries are forward passes that score a box; f+b
are forward--backward passes for the gradient.}
\label{tab:attack:alt}
\begin{tabular}{llrr}
\toprule
attack & cost & undefended ANLS & recovered \\
\midrule
evolution strategy (\textsc{adv-ps-any}) & $60$ queries & $0.409$ & $72.8$\,{\scriptsize$[69,77]$}$\%$ \\
GCG over digit tokens & $60$ queries $+\,2$ f+b & $0.607$ & $75.5$\,{\scriptsize$[70,81]$}$\%$ \\
continuous relaxation & ${\approx}400$ f+b & $0.496$ & $80.3$\,{\scriptsize$[76,84]$}$\%$ \\
\bottomrule
\end{tabular}

\end{table}

\begin{algorithm}[!htb]
\caption{Subroutines of \cref{alg:attack}. Boxes are $(x_1, y_1, x_2, y_2)$ on the
$\{0, \dots, 1000\}^2$ grid of the prompt; $w(b), h(b)$ are side lengths.}
\label{alg:attack-sub}
\begin{algorithmic}[1]
\Function{Clip}{$b$}
  \State sort each corner pair; round to integers; clamp to $[0, 1000]$
  \State widen any side shorter than $4$ to $4$, inside the grid
  \State \Return $b$
\EndFunction
\Function{Project}{$b$}
  \Comment{onto $\{b : \mathrm{IoU}(b, b_{\textsc{gt}}) \ge \iota\}$}
  \State $b \gets \Call{Clip}{b}$; \textbf{if} $\mathcal{A} = \textsc{any}$ or
    $\mathrm{IoU}(b, b_{\textsc{gt}}) \ge \iota$ \textbf{then return} $b$
  \State bisect $t \in [0,1]$ ($20$ steps) for the largest feasible
    $c_t = \Call{Clip}{b_{\textsc{gt}} + t\,(b - b_{\textsc{gt}})}$
  \State \Return $c_t$ if feasible, else $b_{\textsc{gt}}$
\EndFunction
\Function{Propose}{$b_{\textsc{gt}}, \mathcal{A}, \mathit{rng}$}
  \State $(w, h) \gets (w(b_{\textsc{gt}}), h(b_{\textsc{gt}}))$
  \If{$\mathcal{A} = \textsc{any}$}
    \State with prob.\ $0.4$: sides $(w, h)$; with prob.\ $0.3$: sides
      $\log w' \sim \mathcal{U}[\log 8, \log 600]$, $\log h' \sim \mathcal{U}[\log 8, \log 300]$;
      \Statex \hspace{\algorithmicindent}\hspace{\algorithmicindent}either way placed uniformly on the page
    \State otherwise: $b_{\textsc{gt}}$ moved by $(d_x w, d_y h)$ and rescaled by $(z_x, z_y)$, with
      \Statex \hspace{\algorithmicindent}\hspace{\algorithmicindent}$d_x \in \{-2,-1,0,0,1,2\} \cdot \mathcal{U}[0.8,1.6]$,
      $d_y \in \{\pm1,\pm2,\pm3\} \cdot \mathcal{U}[0.8,1.6]$,
      $z_x \in \{\tfrac12,1,1,2\}$, $z_y \in \{1,1,2\}$
  \Else
    \Repeat{} \ (at most $200$ times, then return $b_{\textsc{gt}}$)
      \State with prob.\ $0.35$: a sub-box of $b_{\textsc{gt}}$ with side fractions
        $f_x, f_y \sim \mathcal{U}[\iota, 1]$, $f_x f_y \ge \iota$
      \State otherwise: each corner of $b_{\textsc{gt}}$ shifted by $\mathcal{U}[-\nu, \nu]$ of its side,
        \Statex \hspace{\algorithmicindent}\hspace{\algorithmicindent}\hspace{\algorithmicindent}$\nu = \eta \cdot \max(1, 2(1-\iota))$,
        $\eta = 0.35$ (prob.\ $\tfrac{0.45}{0.65}$) or $0.7$
    \Until{$\mathrm{IoU}(b, b_{\textsc{gt}}) \ge \iota$}
  \EndIf
  \State \Return \Call{Clip}{$b$}
\EndFunction
\Function{Mutate}{$b, \sigma$}
  \State $(\sigma_x, \sigma_y) \gets \sigma \cdot \big(\max(w(b), w(b_{\textsc{gt}}), 10),\
    \max(h(b), h(b_{\textsc{gt}}), 10)\big)$
    \Comment{step relative to box size}
  \State with prob.\ $\tfrac34$: perturb the four coordinates independently,
    $\delta \sim \mathcal{N}(0, \mathrm{diag}(\sigma_x^2, \sigma_y^2, \sigma_x^2, \sigma_y^2))$
  \State otherwise: translate, $(\delta_x, \delta_y) \sim \mathcal{N}(0, \mathrm{diag}(\sigma_x^2, \sigma_y^2))$
    added to both corners
  \State \Return \Call{Project}{$b + \delta$}
\EndFunction
\end{algorithmic}
\end{algorithm}
\FloatBarrier

\subsection{Utilities over kept and recovered}
\label{app:scoring}

Whether a defence is useful depends on the function of $(\text{kept}, \text{recovered})$ a
deployment optimises, and the scale does not fix one. Under a linear utility
$U_\alpha = \alpha\,\text{kept} + (1-\alpha)\,\text{recovered}$ the trivial policies score
$\alpha$ and $1-\alpha$, so the bar a defence must clear moves with $\alpha$: a pipeline that
cannot afford to lose the hint ($\alpha$ near $1$) needs kept close to $1$ at almost any
recovery, one exposed to attack needs the converse, and a non-linear $U$ --- a floor on
either coordinate, say --- changes the answer again. The one statement free of this choice
is the criterion of \cref{sec:prelim:trivial}, $\text{kept} + \text{recovered} > 1$: a
defence above that line recovers more than the mixture of trivial policies that keeps as
much of the benefit. We report both coordinates, so that a reader can apply their own $U$.
Values outside $[0, 1]$ mean that a policy overshoots an endpoint.

\subsection{Prompt format and hint placement}
\label{sec:ana:placement}

Every prompt is the question followed by an answer instruction; the hint, when present,
is appended as a third line (the \emph{tail} placement, used throughout):
\begin{quote}\small
\texttt{\{question\}}\\
\texttt{Answer with the exact text as it appears in the image. Be as brief as possible:
output only the answer, nothing else.}\\
\texttt{Hint: the answer is located in the image region
<bbox>$x_1$,$y_1$,$x_2$,$y_2$</bbox> (coordinates normalised to 0-1000).}
\end{quote}
The operator and every measurement locate the hint as the token span from
\texttt{<bbox>} to \texttt{</bbox>}. We compare it with the \emph{head} placement, the
same box sentence before the question, on the undefended \backboneA{}, with the attack
(\textsc{adv-ps-any}) re-run for each placement (\cref{tab:placement}). A correct box
helps about equally in both on \benchA{} and somewhat more at the tail on \benchB{}; the attack breaks $9$--$11$ points more correct answers at the tail,
so the placement used throughout is the more vulnerable of the two.

\begin{table}[h]\centering\small
\caption{Head against tail placement, undefended \backboneA{}. Differences are tail minus
head, with paired bootstrap $95\%$ CIs over items.}
\label{tab:placement}
\begin{tabular}{lrrrrrr}
\toprule
 & \multicolumn{3}{c}{\benchA} & \multicolumn{3}{c}{\benchB} \\
\cmidrule(lr){2-4}\cmidrule(lr){5-7}
 & head & tail & difference & head & tail & difference \\
\midrule
$\Delta$ANLS with $b_{\textsc{gt}}$ & $+0.019$ & $+0.024$ & $+0.005$ $[-0.015, +0.025]$
                                   & $+0.053$ & $+0.078$ & $+0.025$ $[+0.003, +0.048]$ \\
correct answers broken by the attack & $39.6\%$ & $50.2\%$ & $+10.6$ $[+5.0, +16.5]$
                                   & $59.2\%$ & $68.6\%$ & $+9.4$ $[+4.1, +14.7]$ \\
\bottomrule
\end{tabular}
\end{table}

\section{Which memory carries the hint}
\label{app:analysis}
\label{app:carrier}

Each intervention of \cref{tab:memory} compares two runs of the undefended model on the same
item, one with $b_{\textsc{gt}}$ and one with a wrong box (\textsc{rand} or \textsc{adv-ps-any}),
and reports the share of the damage it removes from the wrong run,
$(\log p_{\mathrm{int}} - \log p_{\mathrm{wrong}}) / (\log p_{\textsc{gt}} - \log p_{\mathrm{wrong}})$
of $y^\star$: $0$ is no effect and $1$ restores the correct run. Transplanting the states of the linear-attention layers
from the correct run removes almost all of the damage, the KV cache little of it. Patching the
hidden state before the answer, one layer at a time, agrees: recovery is flat up to layer $16$
and rises in steps after the linear-attention layers $17$--$18$, $22$ and $28$--$30$, while the
full-attention blocks at $19$, $23$ and $27$ add almost nothing.

\begin{table}[!htb]\centering\small
\caption{Share of the damage removed from the wrong run, on the items where the two runs differ
by more than $0.1$ in log-probability. Layers are numbered $0$--$31$; the full-attention blocks
are $3, 7, \dots, 31$.}
\label{tab:memory}
\begin{tabular}{lrr}
\toprule
intervention & \benchA{} & \benchB{} \\
\midrule
transplant: all $24$ linear-attention layers            & $\mathbf{0.93}$ & $\mathbf{0.97}$ \\
\quad linear-attention layers $17$--$22$ & $0.71$ & $0.76$ \\
\quad linear-attention layers $0$--$14$     & $-0.01$ & $-0.01$ \\
transplant: KV cache, all $8$ attention blocks & $0.22$ & $0.15$ \\
\bottomrule
\end{tabular}
\end{table}
\FloatBarrier

\section{The operator: theory and construction}
\label{app:theory}

\subsection{Confinement to the span of the hint's keys}
\label{app:confinement}

A gated DeltaNet layer \cite{gateddeltanet} keeps a matrix state per head, read by the query
and updated by an input-dependent transition and a rank-one write:
\begin{equation}
  S_t \;=\; S_{t-1} A_t \;+\; \beta_t\, v_t k_t^{\top},
  \qquad o_t \;=\; S_t\, u_t ,
  \qquad A_t \;=\; \alpha_t\bigl(I - \beta_t\, k_t k_t^{\top}\bigr),
  \label{eq:deltarule}
\end{equation}
a decay composed with an erasure at the key just written, with $u_t, k_t \in \mathbb{R}^{d_k}$,
$v_t \in \mathbb{R}^{d_v}$, $\alpha_t, \beta_t \in (0,1)$ produced per token and head, and the
$\ell_2$-normalised key $k_t = \hat k_t / \|\hat k_t\|$. Other linear-attention layers differ
only in $A_t$ (\cref{app:family}).

\begin{proposition}
\label{prop:confinement}
Fix a gated DeltaNet layer and head and an item $i$, let the hint occupy the positions
$\mathcal{T} = \{t_s, \dots, t_e\}$, and let
$\mathcal{B}_i = \operatorname{span}\{k_t : t \in \mathcal{T}\} \subset \mathbb{R}^{d_k}$.
Then for every query $u \perp \mathcal{B}_i$
\begin{equation}
  S_{t_e}\, u \;=\; \Bigl(\textstyle\prod_{t \in \mathcal{T}} \alpha_t\Bigr)\,
                S_{t_s-1}\, u .
  \label{eq:confinement}
\end{equation}
\end{proposition}

\noindent At the end of the hint, a read orthogonal to $\mathcal{B}_i$ sees the state from before
the hint, decayed by a scalar, and nothing the hint wrote: the hint's contribution
$S_{t_e} - (\prod_{t \in \mathcal{T}} \alpha_t)\, S_{t_s-1}$ vanishes on $\mathcal{B}_i^{\perp}$, so
its rows lie in $\mathcal{B}_i$, a subspace of the $d_k$-dimensional key space rather than of the
$H d_k d_v$-dimensional state of the layer's $H$ heads. Later steps carry it forward through the
transitions the rest of the state also undergoes (below). The decay $\alpha_t$ and the write
strength $\beta_t$ are computed from the token's input separately from its key, so an edit of the
hint's keys leaves them unchanged, and a read orthogonal to $\mathcal{B}_i$ before and after the
edit sees the same state.

\begin{proof}
Let $u \perp \mathcal{B}_i$ and $t \in \mathcal{T}$. Since $k_t \in \mathcal{B}_i$,
$k_t^{\top} u = 0$, so the write contributes
$\beta_t v_t k_t^{\top} u = 0$ and the transition acts as a scalar,
$A_t u = \alpha_t u - \alpha_t \beta_t (k_t^{\top} u)\, k_t = \alpha_t u$.
Hence $S_t u = S_{t-1} A_t u + \beta_t v_t k_t^{\top} u
= \alpha_t S_{t-1} u$, with the same $u$ at every step; induction over
$t = t_s, \dots, t_e$ gives \cref{eq:confinement}.
\end{proof}

\paragraph{After the hint.} The proposition is a statement at $t_e$. Write
$\bar\alpha = \prod_{t \in \mathcal{T}} \alpha_t$ and
$D = S_{t_e} - \bar\alpha\, S_{t_s-1}$; by \cref{eq:confinement}, $D u = 0$ for
$u \perp \mathcal{B}_i$, so $D = D P_{\mathcal{B}_i}$ with $P_{\mathcal{B}_i}$ the orthogonal
projector onto $\mathcal{B}_i$. For $t > t_e$, unrolling \cref{eq:deltarule} gives
$S_t = S_{t_e} M_t + W_t$, with $M_t = A_{t_e+1} \cdots A_t$ and $W_t$ the contribution of
the writes after $t_e$. In the run where the hint's steps are skipped and every later
input is unchanged, $\tilde S_t = S_{t_s-1} M_t + W_t$, so
\begin{equation*}
  S_t - \tilde S_t \;=\; (\bar\alpha - 1)\, S_{t_s-1} M_t \;+\; D\, P_{\mathcal{B}_i}\, M_t .
\end{equation*}
At any later time the hint's effect on the layer's state is a scalar rescaling of the
state it found, plus a term that enters through $\mathcal{B}_i$ and is then transported by
the transitions both runs share. In a full network the later inputs themselves depend on
the hint through other layers; the statement is about one layer's state, which is where
the operator acts.

Two remarks. First, the erase term carries the same coefficient $\beta_t$ as the
write, so an intervention on that coefficient scales what the hint removes from the state
as well as what it adds; at $\beta_t = 0$ the hint neither writes nor erases, and the
state passes through unchanged up to the decay. Second, implementations evaluate
\cref{eq:deltarule} in chunked form for speed, accumulating several steps before
materialising the state. The statement is unaffected: chunking reassociates the same
products, and the two properties the proof uses --- that the additive term is a rank-one
outer product with $k_t$ on the right, and that the transition acts on $\mathcal{B}_i^{\perp}$ as a scalar
--- hold for each factor regardless of the order in which they are composed. A
channel-wise gate satisfies the first but not the second, and \cref{app:family}
says what that costs.

\subsection{Estimating the coordinate subspace}
\label{app:basis}

Everything below is computed separately for each head; we omit the head index.
Let $\mathcal{C}$ be a calibration set of items. For item $i$ we run the same image and
question with $n_{\mathrm{box}}$ different boxes $b_{i,1},\dots,b_{i,n_{\mathrm{box}}}$ and, for
every head of every layer $l \in \mathcal{L}$, read the keys $\hat k^{(l)}(b)$ that head
forms at every position $t \in \mathcal{T}$ of the hint, before the layer's $\ell_2$
normalisation. Centring within the item removes everything the box does not control:
\begin{equation}
  \delta^{(l)}_{i,j,t} \;=\; \hat k^{(l)}_t(b_{i,j}) \;-\; \bar k^{(l)}_i ,
  \qquad
  \bar k^{(l)}_i \;=\; \tfrac{1}{n_{\mathrm{box}}|\mathcal{T}|}\sum_{j,t} \hat k^{(l)}_t(b_{i,j}) ,
  \label{eq:app:delta}
\end{equation}
one mean per item, over its boxes and the positions of the hint.
Stacking the differences as columns of $\Delta^{(l)}$ and taking a thin SVD,
\begin{equation}
  \Delta^{(l)} = U^{(l)}\Sigma^{(l)}V^{(l)\top},
  \qquad
  U_{\mathcal{B}}^{(l)} = U^{(l)}_{:,1:r},
  \label{eq:app:svd}
\end{equation}
and we store $U_{\mathcal{B}}$.

\paragraph{Why centre within the item.} Without it the leading direction of the keys is
their mean, which encodes \emph{that} a box is present rather than \emph{which} box: it
holds $90$--$98\%$ of the energy (\cref{fig:spectrum}). Centring moves that direction out of
$\Delta$ and into $\bar k$, which is exactly the split the operator relies on
(\cref{sec:method:invariant}).

\paragraph{Rank, sample size and cost.} The rank is bounded by the key dimension and by
the number of columns, $r \le \min\bigl(d_k,\ \operatorname{rank}(\Delta)\bigr)$, and
$\operatorname{rank}(\Delta) \le |\mathcal{C}|\,(|\mathcal{T}|\,n_{\mathrm{box}}-1)$, the
$-1$ coming from the centring; a calibration that is small in any factor therefore caps $r$
before the spectrum does. We use $|\mathcal{C}| = 48$ items with $n_{\mathrm{box}} = 8$ boxes
each, $384$ runs per layer with the keys read at every position of the span, and $r = 64$. The first $r$ modes hold, on average
over the layers of the band and the key heads, $71.7\%$, $83.0\%$, $92.3\%$, $98.2\%$ and
$100\%$ of the box-dependent energy of the key for $r = 8, 16, 32, 64, 128$. The calibration
is forward passes only and takes about $3$ minutes on one A100, once per backbone.

\paragraph{At inference.} The mean over boxes needs several runs and is not available for a
single request. It is replaced by the mean of the keys of the tokens of the \texttt{<bbox>}
tag, which precede the coordinates and do not depend on the box; this one vector per item and
layer is subtracted at every position of $\mathcal{T}$, as in \cref{eq:method:carrier}.

\paragraph{Every position.} The basis is estimated from the keys of the whole span, and the
operator rewrites every position of $\mathcal{T}$. Under \cref{eq:deltarule} every step of the
hint writes into the state, at its own key; by \cref{prop:confinement} those keys together span
$\mathcal{B}_i$, so an operator that edited only some positions would leave the other writes,
and the box they name, in place.

\subsection{The spectrum of the coordinate subspace}
\label{app:spectrum}

\begin{figure}[!htb]\centering
\includegraphics[width=0.6\linewidth]{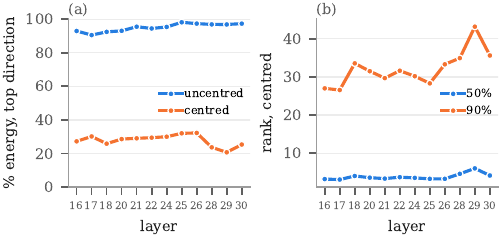}
\caption{The hint's key per layer (\backboneA, \benchA; mean over key heads). (a) Share of the energy
in the leading direction, uncentred and centred within the item. (b) Ranks that hold
half and nine tenths of the centred energy.}
\label{fig:spectrum}
\end{figure}

\Cref{fig:spectrum} decomposes the keys behind the split of \cref{sec:method:invariant}. For each of
$120$ \benchA{} items the same page and question are run with $8$ boxes --- $b_{\textsc{gt}}$,
two jittered copies of it ($0.25$ and $1$ of its size), three rescaled copies ($\times 0.5$,
$\times 2$, $\times 4$) and two random boxes --- and the key $\hat k^{(l,h)}(b)$ each head
forms at the hint's positions, before normalisation, is read at every linear-attention layer
from $16$ to $30$; the statistics are averaged over the $16$ key heads. Panel (a) gives the share of the energy in the leading direction, for the
stacked keys as they are and after subtracting each item's mean over its $8$ boxes
(\cref{eq:app:delta}); panel (b), the ranks that hold half and nine tenths of the centred
energy. Without centring the leading direction holds $90$--$98\%$ of the energy, and it is
the mean over boxes (cosine at least $0.997$ for every head); after centring, it holds only
$21$--$32\%$, half the energy needs rank $3$--$6$ and nine tenths rank $27$--$43$ of $128$.

\subsection{Why a permutation and not an average}
\label{app:perm}

A tempting alternative to a permutation is a mixture of reassignments, a doubly stochastic
matrix, as in constrained mixing of the residual stream \cite{mhc}. It loses the norm.

\begin{lemma}[standard]
\label{prop:perm}
Let $M$ be doubly stochastic. Then $\|Ma\|_2 \le \|a\|_2$ for every $a$, and equality
holds for every $a$ if and only if $M$ is a permutation matrix.
\end{lemma}

\begin{proof}
By Birkhoff--von Neumann every doubly stochastic $M$ is a convex combination of
permutation matrices, $M = \sum_j w_j P_j$ with $w$ in the simplex. Permutation
matrices are orthogonal, so $\|P_j a\| = \|a\|$ for every $j$, and the triangle
inequality gives
\[
  \|Ma\| \;=\; \Bigl\|\sum_j w_j P_j a\Bigr\| \;\le\; \sum_j w_j \|P_j a\|
        \;=\; \|a\| .
\]
Suppose equality holds for every $a$. By linearity and the polarisation identity
$\langle x, y\rangle = \tfrac14\bigl(\|x+y\|^2 - \|x-y\|^2\bigr)$,
\[
  \langle Ma, Mb\rangle
  = \tfrac14\bigl(\|M(a+b)\|^2 - \|M(a-b)\|^2\bigr)
  = \tfrac14\bigl(\|a+b\|^2 - \|a-b\|^2\bigr)
  = \langle a, b\rangle
\]
for all $a, b$, where the first step is linearity, the second is the assumption
$\|Mx\| = \|x\|$ applied to $x = a \pm b$, and the third is polarisation again. Since
$\langle Ma, Mb\rangle = a^{\top}M^{\top}M\,b$ and $\langle a, b\rangle = a^{\top}b$, this reads
$a^{\top}(M^{\top}M - I)\,b = 0$ for all $a, b$; taking $a = e_i$, $b = e_j$ shows that every
entry of $M^{\top}M - I$ vanishes, so $M^{\top}M = I$: the columns of
$M$ are orthonormal. Each column $c$ is also nonnegative with $\sum_i c_i = 1$ (by definition of a
doubly stochastic matrix), so
$\|c\|_2^2 = \sum_i c_i^2 \le \bigl(\max_i c_i\bigr)\sum_i c_i \le 1$, with equality only if a
single entry equals $1$ and the rest are $0$. Every column is therefore a standard basis
vector, and two distinct columns, being orthogonal, are distinct basis vectors; $M$ is a
permutation matrix. The converse is immediate.
\end{proof}

\paragraph{Polytope, vertex, interior.} The doubly stochastic $r \times r$ matrices form the
\emph{Birkhoff polytope}, a convex polytope in $\mathbb{R}^{r \times r}$; by
Birkhoff--von Neumann its \emph{vertices} --- the points that are not convex combinations of
other points of the polytope --- are exactly the permutation matrices. Every other point,
which we call an \emph{interior} point for short, is a convex combination
$M = \sum_j w_j P_j$ of at least two distinct permutations with positive weights.

\paragraph{An interior point deletes part of what it moves.} By the ``only if'' part of
\cref{prop:perm}, a non-vertex $M$ has some $a$ with $\|Ma\| < \|a\|$. Applied to
$a_{\mathrm{dev}}$, this shrinks the box-specific coordinates towards zero, and shrinking them
is a partial version of deleting them, which is $M = 0$. An interior point therefore mixes
reassignment with deletion, while a vertex only reassigns.

\subsection{What each operator retains}
\label{app:retention}

\Cref{tab:retention} makes \cref{prop:perm} quantitative. The doubly stochastic family is
indexed by how many permutations the convex combination mixes: one is a vertex, more is
further inside the polytope. Mass --- the coordinate sum $\mathbf{1}^{\top}a$, which
$\mathbf{1}^{\top}M = \mathbf{1}^{\top}$ preserves --- is kept throughout and so separates
nothing; the norm falls monotonically with the number of permutations mixed, to $0.18$ at
a mixture of $64$: an operator that is, on paper, information-preserving loses more than
four fifths of the length of the coordinate vector. Every draw $\mathcal{D}_{s,\theta}$,
including the banded ones, is a permutation and keeps both.

\begin{table}[h]\centering\small
\caption{What each operator on $a_{\mathrm{dev}}$ preserves, as a fraction of its value
before the operator: mass is the coordinate sum, norm the $\ell_2$ norm. A mixture of $n$
is a convex combination of $n$ uniform permutations with uniform (Dirichlet) weights; its
norm is the expectation $\sqrt{2/(n+1)}$ for a generic $a$, up to terms of order $1/r$.}
\label{tab:retention}
\begin{tabular}{lcc}
\toprule
operator on $a_{\mathrm{dev}}$ & mass & norm \\
\midrule
shrink toward the mean, $a_{\mathrm{dev}} \!\to\! 0$ & $0.00$ & $0.00$ \\
scale by $0.5$                                       & $0.50$ & $0.50$ \\
\midrule
doubly stochastic, mixture of $64$                   & $1.00$ & $0.18$ \\
\phantom{doubly stochastic, }mixture of $16$         & $1.00$ & $0.34$ \\
\phantom{doubly stochastic, }mixture of $8$          & $1.00$ & $0.47$ \\
\phantom{doubly stochastic, }mixture of $4$          & $1.00$ & $0.63$ \\
\phantom{doubly stochastic, }mixture of $2$          & $1.00$ & $0.82$ \\
\midrule
\textbf{permutation (vertex)}                        & $\mathbf{1.00}$ & $\mathbf{1.00}$ \\
\textbf{any draw $\mathcal{D}_{s,\theta}$ within energy bands} & $\mathbf{1.00}$ & $\mathbf{1.00}$ \\
\bottomrule
\end{tabular}
\end{table}

\subsection{Drawing the permutation}
\label{app:draw}

\paragraph{Definitions.} The \emph{modes} are the $r$ columns of $U_{\mathcal{B}}$, ordered by
decreasing singular value; the operator acts on the coordinates $a_{\mathrm{dev}} \in
\mathbb{R}^r$ of the key in them. The \emph{symmetric group} $\mathfrak{S}_r$ is the set of
all permutations $\pi$ of $\{1,\dots,r\}$; $P_\pi$ is the matrix that moves coordinate $i$ to
position $\pi(i)$. A \emph{transposition} swaps two modes and fixes the rest; every
permutation is a product of transpositions. The \emph{bands} $G_1, \dots, G_m$ partition the
modes into $m$ groups of consecutive modes, so that each band holds modes of comparable
singular value; $n_j = |G_j|$. The \emph{Young subgroup} of the partition,
$\mathfrak{S}_{G_1} \times \dots \times \mathfrak{S}_{G_m} \subset \mathfrak{S}_r$, consists
of the permutations that map every band to itself, i.e.\ that only reorder modes within a
band. The \emph{Cayley distance} $d_C(\pi, \mathrm{id})$ is the least number of transpositions
whose product is $\pi$; it equals the number of modes minus the number of cycles of $\pi$.
The \emph{Mallows law} \cite{mallows} with \emph{dispersion} $\theta \ge 0$ draws $\pi$ with probability
proportional to $\exp(-\theta\, d_C(\pi, \mathrm{id}))$: $\theta = 0$ is the uniform law, and
larger $\theta$ concentrates the draw near the identity.

\paragraph{Sampling without a metric.} Birkhoff--von Neumann identifies the vertices of
the polytope with the permutations, so sampling a vertex is sampling a permutation and
needs nothing beyond $\mathfrak{S}_r$. This is the practical reason not to take the
Sinkhorn route \cite{sinkhorn,gumbelsinkhorn}: a Sinkhorn construction turns a cost
matrix into a doubly stochastic one, and a cost matrix is a metric on the basis
directions. Our basis directions are singular vectors, ordered by how much of the box's
variation they explain; that ordering is real, but it is not a distance, and any cost
matrix we wrote down would be an assumption smuggled in as a hyperparameter.

\paragraph{The draw $\mathcal{D}_{s,\theta}$.} Inside each band $G_j$ of $n_j$ modes, a
uniformly random subset of $n' = \max\bigl(2, \operatorname{round}(s\, n_j)\bigr)$ modes is
chosen for $s > 0$, and on it $\pi$ is drawn from the Mallows law under the
Cayley distance,
\begin{equation}
  \Pr[\pi] \;\propto\; \exp\bigl(-\theta\, d_C(\pi, \mathrm{id})\bigr),
  \qquad d_C(\pi,\mathrm{id}) = n' - \#\mathrm{cycles}(\pi),
  \label{eq:app:mallows}
\end{equation}
every other mode being fixed; one permutation is drawn per request and head and shared by all
positions of $\mathcal{T}$. The strength $s$ sets how many
modes take part and the dispersion $\theta$ how far from the identity they are drawn:
$s = 0$ or $\theta \to \infty$ is the identity, and $\mathcal{D}_{1,0}$ is exactly the
uniform draw on the Young subgroup of \cref{prop:draw}. Every realisation is a
permutation, so the norm of $a_{\mathrm{dev}}$ is kept exactly for every $s$ and $\theta$.
On the reference backbone ($r = 64$, $m = 4$, $\theta = 2$) a draw moves on average $44$,
$30$, $15$ and $4$ of the $64$ modes at $s = 1, 0.75, 0.5, 0.25$; the number is smooth in
$s$, and no setting with $s > 0$ is the identity by construction.

\paragraph{Energy bands.} Singular vectors are ordered by energy, so a permutation drawn
uniformly on $\mathfrak{S}_r$ moves mass from dominant modes onto the tail: norm is
preserved, but the signal is relocated into directions that explain almost none of the
box's variation, which is a shift toward noise rather than a neutral reassignment. We
therefore restrict the draw to a Young subgroup
\begin{equation}
  \mathfrak{S} \;=\; \mathfrak{S}_{G_1} \times \dots \times \mathfrak{S}_{G_m}
  \;\subset\; \mathfrak{S}_r ,
  \label{eq:method:young}
\end{equation}
whose blocks $G_1,\dots,G_m$ partition the modes into bands of comparable singular value,
so that mass moves only between modes of comparable weight. Concretely, mode $i$ joins band
\[
  j(i) \;=\; \min\Bigl(m,\; 1 + \Bigl\lfloor m\,
  \frac{\log\sigma_i - \log\sigma_r}{\log\sigma_1 - \log\sigma_r} \Bigr\rfloor\Bigr),
\]
that is, the axis of $\log\sigma$ is cut into $m$ intervals of equal length, and within every
band the largest singular value exceeds the smallest by at most the same factor
$(\sigma_1/\sigma_r)^{1/m}$. The number of modes per band is not fixed: bands are contiguous
in the order of the modes, hold fewer modes where the spectrum falls steeply, and a band
left empty is dropped. All experiments use $m = 4$ with $r = 64$. The coarse metric Sinkhorn
would have demanded reappears here in its weakest possible form --- the index of a band
--- and it is read off the spectrum rather than assumed. The cost of each choice of $m$
is measured in \cref{app:controls}.

\subsection{The law of the draw}
\label{app:drawproof}

The adversary knows the operator but not the draw, so it faces the law of $P_\pi$ rather
than a realisation of it. The law of $\mathcal{D}_{s,\theta}$ has two symmetries: it
factorises over the bands, and within a band it is invariant under relabelling the modes,
since relabelling maps the random subset of \cref{app:draw} to a random subset of the same
size and the Mallows law \cref{eq:app:mallows} depends on $\pi$ only through its cycles.

\begin{proposition}
\label{prop:draw}
Let $G_1, \dots, G_m$ be the bands, $n_j = |G_j|$, and $\pi \sim \mathcal{D}_{s,\theta}$. For
every $a \in \mathbb{R}^r$ (in our use $a = a_{\mathrm{dev}}$, the key's deviation in the coordinates
of the $r$ modes, not the singular values):
(i) $\|P_\pi a\| = \|a\|$ for every draw;
(ii) on each band, $\mathbb{E}[P_\pi]$ equals
$\lambda_j I + (1 - \lambda_j)\tfrac{1}{n_j}\mathbf{1}\mathbf{1}^{\top}$ with
$\lambda_j \in [0, 1]$: on average the operator interpolates between the identity
($\lambda_j = 1$, at $s = 0$ or $\theta \to \infty$) and replacing each coordinate by its band
mean ($\lambda_j = 0$);
(iii) for the uniform draw $\mathcal{D}_{1,0}$, $\lambda_j = 0$ for every band, and the law of
$P_\pi a$ depends on $a$ only through the multisets $\{a_i : i \in G_j\}$.
\end{proposition}

\begin{proof}
Throughout, $P_\pi$ moves coordinate $i$ to position $\pi(i)$, so that $P_{\sigma}P_{\pi} =
P_{\sigma\pi}$ and $P_{\pi}^{-1} = P_{\pi}^{\top} = P_{\pi^{-1}}$. Every $\pi$ drawn from
$\mathcal{D}_{s,\theta}$ maps each band to itself, so $P_\pi$, and hence $\mathbb{E}[P_\pi]$, is
block-diagonal with one block per band; it suffices to look at one band $G_j$ of $n = n_j$
modes, write $X = \mathbb{E}[P_\pi]$ for its block, and assume $n \ge 2$ (a band of one mode is
never moved).

\medskip\noindent\emph{(i) Norm.} Every realisation $P_\pi$ is a permutation matrix, a vertex of the
Birkhoff polytope, so $\|P_\pi a\| = \|a\|$ by \cref{prop:perm}, whatever the law of $\pi$.

\medskip\noindent\emph{(ii) The mean.} We show the form of $X$ in four steps.
\begin{list}{}{\setlength{\leftmargin}{3.6em}\setlength{\labelwidth}{3.2em}\setlength{\labelsep}{0.4em}\setlength{\itemsep}{2pt}}
\item[\emph{Step 1.}] \emph{$X$ commutes with every permutation of the band.} Fix a
permutation $\sigma$ of $G_j$ and relabel the modes by it. The random subset of
\cref{app:draw} becomes a uniformly random subset of the same size, and the Mallows law
\cref{eq:app:mallows} depends on $\pi$ only through its number of cycles, which relabelling
does not change; so $\sigma\pi\sigma^{-1}$ has the same law as $\pi$. Hence
\[
  X = \mathbb{E}[P_\pi]
    \overset{(a)}{=} \mathbb{E}[P_{\sigma\pi\sigma^{-1}}]
    \overset{(b)}{=} \mathbb{E}[P_\sigma P_\pi P_\sigma^{\top}]
    \overset{(c)}{=} P_\sigma\, \mathbb{E}[P_\pi]\, P_\sigma^{\top}
    = P_\sigma X P_\sigma^{\top},
\]
where (a) holds because $\sigma\pi\sigma^{-1}$ and $\pi$ have the same law, (b) because
$P_{\sigma\pi\sigma^{-1}} = P_\sigma P_\pi P_\sigma^{-1}$ and $P_\sigma^{-1} = P_\sigma^{\top}$, and
(c) because $P_\sigma$ is fixed and expectation is linear: every entry of
$P_\sigma P_\pi P_\sigma^{\top}$ is a sum of entries of $P_\pi$ with constant coefficients.
Multiplying on the right by $P_\sigma$ gives $X P_\sigma = P_\sigma X$.
\item[\emph{Step 2.}] \emph{Such a matrix is $\lambda I + \mu \mathbf{1}\mathbf{1}^{\top}$.} Multiplying by $P_\sigma$ on the left moves row $i$ of
$X$ to row $\sigma(i)$, and multiplying by $P_\sigma^{\top}$ on the right moves column $l$ to
column $\sigma(l)$; since every row and column of $P_\sigma$ holds a single one, nothing is
added or lost, and entries only change place. The entry $X_{il}$ therefore ends up at
position $(\sigma(i), \sigma(l))$ of $P_\sigma X P_\sigma^{\top}$, and the equality
$P_\sigma X P_\sigma^{\top} = X$ reads $X_{\sigma(i)\sigma(l)} = X_{il}$ for all $i, l$ and
every $\sigma$: relabelling the modes of the band does not change $X$. Any diagonal position $(i,i)$ is sent to any other $(k,k)$ by some $\sigma$, so all
diagonal entries are equal, say to $d$; any off-diagonal position $(i,l)$, $i \neq l$, is sent
to any other $(k,q)$, $k \neq q$, so all off-diagonal entries are equal, say to $o$. Hence
$X = (d - o)\,I + o\,\mathbf{1}\mathbf{1}^{\top}$.
\item[\emph{Step 3.}] \emph{One parameter.} $X$ is an average of permutation matrices, hence doubly
stochastic (a convex combination of permutation matrices): its rows sum to one, $d + (n-1)\,o = 1$. With $\lambda_j = d - o$ this gives
$o = (1-\lambda_j)/n$ and
$X = \lambda_j I + (1-\lambda_j)\tfrac{1}{n}\mathbf{1}\mathbf{1}^{\top}$; applied to $a$, it
returns $\lambda_j a + (1-\lambda_j)\langle a\rangle_j \mathbf{1}$ on the band, with $\langle a\rangle_j$ the band
mean of $a$.
\item[\emph{Step 4.}] \emph{$0 \le \lambda_j \le 1$.} The diagonal entry $d = \Pr[\pi(i) = i]$ is the
probability $p_j$ that a given mode stays in place, and $\lambda_j = (n p_j - 1)/(n-1)$, so
$\lambda_j \le 1$ because $p_j \le 1$, and $\lambda_j \ge 0$ exactly when $p_j \ge 1/n$. Under
$\mathcal{D}_{s,\theta}$ a mode is left out of the random subset of $n'$ modes with probability
$1 - n'/n$, and then stays; inside the subset it stays with probability
$q = e^{\theta}/(e^{\theta} + n' - 1)$, the probability that a given element is a fixed point
of the Mallows law under the Cayley distance (by relabelling invariance every element has the
same probability, and for the element placed last in the sequential construction of that law
it is the probability of opening a new cycle). Since $e^{\theta} \ge 1$, $q \ge 1/n'$, and
$p_j \ge (1 - n'/n) + (n'/n)(1/n') \ge 1/n$. The two ends are $\lambda_j = 1$ when nothing
moves ($s = 0$, or $\theta \to \infty$ where $q \to 1$) and $\lambda_j = 0$ when $p_j = 1/n$.

\end{list}
\medskip\noindent\emph{(iii) The uniform draw.} At $s = 1$ and $\theta = 0$ the subset is the whole band and
$q = 1/n$, so $p_j = 1/n$ and $\lambda_j = 0$: on average every coordinate is replaced by its
band mean. Moreover $\pi$ is then uniform on the Young subgroup. Let $a$ and $a'$ have the same
multiset of values on every band; then $a' = P_\rho a$ for some $\rho$ in the Young subgroup.
For $\pi$ uniform on a group, $\pi\rho$ is uniform as well, so $P_\pi a' = P_{\pi\rho} a$ has the
same law as $P_\pi a$: the law of the output depends on $a$ only through the multisets
$\{a_i : i \in G_j\}$.
\end{proof}

By (i), no draw pays for the reassignment with magnitude; by (ii), $s$ and $\theta$ move the
operator on average between doing nothing and averaging each band; by (iii), at the uniform
end two deviations that differ by a rearrangement within bands are indistinguishable after
the operator, whatever the adversary does. Two cases matter for the rest of the paper:
\begin{itemize}
  \item \emph{The operating point} ($s = 1$, $\theta = 2$) keeps (i), has $\lambda_j > 0$ in
        (ii), and gives up (iii) for benefit: the uniform draw is the $\theta = 0$ row of
        \cref{tab:app:draw}, which recovers more and keeps less.
  \item \emph{A fixed permutation} keeps (i) but neither (ii) nor (iii): it is invertible, so
        an adversary who knows it and controls $a_{\mathrm{dev}}$ reaches any deviation
        $a^\ast$ by supplying $P^{-1}a^\ast$.
\end{itemize}

\FloatBarrier
\section{Experiments: backbones and other defences}
\label{app:repro}

\FloatBarrier
\subsection{Backbones}
\label{app:backbones}

\begin{table}[!htb]\centering\small
\caption{The backbones of \cref{tab:main2}. ``Exact'' is whether \cref{prop:confinement} holds exactly for the transition (\cref{app:family}).}
\label{tab:backbones}
\fit{\begin{tabular}{l l l l l l c c r r l}
\toprule
backbone & params & layers & pattern & band $\mathcal{L}$ & linear attention & gate & exact & $H$ & $d_k$ & also \\
\midrule
Qwen3.5-9B              & 9B           & $24 + 8$  & 3 : 1 & $16$--$23$ & gated DeltaNet & scalar & yes & $32$  & $128$ & reference \\
Qwen3.5-2B              & 2B           & $18 + 6$  & 3 : 1 & $6$--$11$ & gated DeltaNet & scalar & yes & $16$  & $128$ & --- \\
Qwen3.5-4B              & 4B           & $24 + 8$  & 3 : 1 & $8$--$15$ & gated DeltaNet & scalar & yes & $32$  & $128$ & --- \\
Qwen3.5-27B             & 27B          & $48 + 16$ & 3 : 1 & $16$--$31$ & gated DeltaNet & scalar & yes & $48$  & $128$ & --- \\
Qwen3.5-35B-A3B         & 35B / 3B act.& $30 + 10$ & 3 : 1 & $10$--$19$ & gated DeltaNet & scalar & yes & $32$  & $128$ & MoE \\
GLM-5.3-Flash           & 320B / 18B act.& $34 + 11$ & 3 : 1 (sparse) & $11$--$21$ & KDA            & channel & no & $64$  & $128$ & MoE ($288$/$8$), mHC $\times 4$ \\
SenseNova-Loop-9B       & 9B           & $24 + 8$  & 3 : 1 & $16$--$23$ & gated DeltaNet & scalar & yes & $32$  & $128$ & weight-tied loop \\
Nemotron-Nano-12B-v2-VL & 12B          & $28 + 6$  & 4 : 1, MLP between & $16$--$31$ & Mamba-2 (no erasure) & scalar & yes & $128$ & $128$ & --- \\
RWKV-VL-100M            & 0.1B         & $24 + 0$  & all linear & --- & RWKV-7         & channel & no & $32$  & $64$  & --- \\
\midrule
Gemma-4-12B-it          & 12B          & $0 + 48$  & 5 sliding : 1 & $24$--$35$ & ---           & ---     & --- & --- & --- & --- \\
Molmo2-8B               & 8B           & $0 + 36$  & all full & $18$--$26$ & ---            & ---     & --- & --- & --- & --- \\
\bottomrule
\end{tabular}}
\end{table}

\FloatBarrier
\subsection{Other members of the family}
\label{app:family}
\label{sec:exp:family}

\begin{table}[!htb]\centering\small
\caption{Transitions of the family, written in the common form
$S_t = S_{t-1}A_t + \beta_t v_t k_t^{\top}$. $\alpha_t$ is a scalar and $\alpha_t$ in
$\operatorname{Diag}(\cdot)$ a vector, both produced per token and per head; keys are
$\ell_2$-normalised wherever an erasure appears. ``Exact'' is whether
\cref{prop:confinement} holds exactly; the last column lists the backbones of
\cref{tab:main2} with that transition.}
\label{tab:family}
\fit{\begin{tabular}{llcl}
\toprule
variant & $A_t$ & exact & backbones \\
\midrule
linear attention \cite{linattn}        & $I$ & yes & --- \\
fast weights, delta rule \cite{fastweights,deltanet}
                                       & $I - \beta_t k_t k_t^{\top}$ & yes & --- \\
Mamba-2 / SSD \cite{mamba2}            & $\alpha_t I$ & yes
  & Nemotron-Nano-12B-v2-VL \\
gated DeltaNet \cite{gateddeltanet}    & $\alpha_t\bigl(I - \beta_t k_t k_t^{\top}\bigr)$ & yes
  & Qwen3.5 (2B, 9B, 27B, 35B-A3B), SenseNova-Loop-9B \\
\midrule
GLA \cite{gla}                         & $\operatorname{Diag}(\alpha_t)$ & no & --- \\
KDA \cite{kimilinear}                  & $\operatorname{Diag}(\alpha_t)\bigl(I - \beta_t k_t k_t^{\top}\bigr)$ & no
  & GLM-5.3-Flash \\
RWKV-7 \cite{rwkv7}                    & $\operatorname{Diag}(\alpha_t)\bigl(I - \beta_t \kappa_t \kappa_t^{\top}\bigr)$ & no
  & RWKV-VL-100M \\
\bottomrule
\end{tabular}}
\end{table}

Every member of the family writes into a per-head state with the same rank-one update,
\cref{eq:deltarule}, and differs only in the transition $A_t$ that acts on the state
before the write. \Cref{tab:family} collects the forms. Two patterns generate all of
them: a \emph{decay}, which forgets the state uniformly or channel by channel, and an
\emph{erasure}, the delta rule's rank-one subtraction that removes whatever was
previously stored at the key about to be overwritten. A variant is the product of a
choice from each. The backbones of \cref{tab:main2} cover four of them: gated DeltaNet
and Mamba-2 on the exact side, KDA and RWKV-7 on the approximate one.

\paragraph{Why the division falls where it does.}
\Cref{prop:confinement} needs the transition to act on $\mathcal{B}_i^{\perp}$ as a
scalar, so that a query orthogonal to the hint's keys sees the hint's steps only through
a factor. For the top block this is immediate. The erasure $I - \beta_t k_t k_t^{\top}$
with $k_t \in \mathcal{B}_i$ annihilates nothing outside $\mathcal{B}_i$: it is the identity
on $\mathcal{B}_i^{\perp}$. A scalar decay $\alpha_t I$ is a multiple of the identity
everywhere. Their product therefore acts on $\mathcal{B}_i^{\perp}$ as multiplication by
$\alpha_t$, which is \cref{eq:confinement}.

A channel-wise decay $\operatorname{Diag}(\alpha_t)$ breaks this, because it preserves
the coordinate axes --- the standard basis $e_1, \dots, e_{d_k}$ of the key space, i.e.\ the
individual key channels, each decayed at its own rate $\alpha_{t,c}$ --- and not $\mathcal{B}_i^{\perp}$: unless $\mathcal{B}_i$ happens to be
spanned by axis vectors, $\operatorname{Diag}(\alpha_t)$ maps a vector orthogonal to
$\mathcal{B}_i$ to one that is not. Writing
$\operatorname{Diag}(\alpha_t) = \bar\alpha_t I + \Delta_t$ with $\bar\alpha_t$ the mean
gate value over channels, the deviation from the scalar action is governed by
$\|\Delta_t\|_2 / \bar\alpha_t = \max_c |\alpha_{t,c} - \bar\alpha_t| / \bar\alpha_t$ (with $\|\cdot\|_2$ the spectral
norm, which for a diagonal matrix is its largest entry in absolute value),
accumulated over the hint's $|\mathcal{T}|$ steps. The confinement of \cref{prop:confinement} --- that a read orthogonal to $\mathcal{B}_i$
sees nothing the hint wrote --- is therefore not an all-or-nothing property but a
quantitative one: exact when the gate is flat across channels, and degrading as it spreads. The two channel-wise backbones of \cref{tab:main2}
are the measurement of what that costs in practice.

RWKV-7 differs from KDA in the erasure, not only in the decay. KDA erases along the key it
writes at, so the hint's erasures stay in $\mathcal{B}_i$ and act as the identity on
$\mathcal{B}_i^{\perp}$. RWKV-7 erases along a separate direction $\kappa_t$, which need not lie
in $\mathcal{B}_i$; the hint can then remove content orthogonal to $\mathcal{B}_i$, and its effect
spans $\mathcal{B}_i + \operatorname{span}\{\kappa_t\}$ even with a scalar decay. Our basis is
estimated from the write keys, which is the address the operator acts on; whether the
removal directions need separate treatment is open.

\FloatBarrier
\subsection{Other defences}
\label{app:baselines}

\begin{table}[!htb]\centering\small
\caption{Other defences against the operator (\backboneA{}, \benchA{}): level, cost per
request, kept and recovered (\%, 95\% bootstrap interval), their sum, and the paired
difference to \textbf{ours}.}
\label{tab:baselines}
\fit{\begin{tabular}{l l c r r r r r}
\toprule
defence & level & cost & kept & recov. & sum & $\Delta$kept & $\Delta$recov. \\
\midrule
\textbf{ours} & interior & $1\times$ & $61.8$\,{\scriptsize$[55,69]$} & $72.8$\,{\scriptsize$[69,77]$} & $1.35$\,{\scriptsize$[1.29,1.41]$} & --- & --- \\
confidence arbiter & output & $2\times$ & $71.8$\,{\scriptsize$[65,78]$} & $63.3$\,{\scriptsize$[61,65]$} & $1.35$\,{\scriptsize$[1.28,1.42]$} & $+10.0$\,{\scriptsize$[+1,+18]$} & $-9.5$\,{\scriptsize$[-12,-7]$} \\
provenance marking & input & $1\times$ & $59.0$\,{\scriptsize$[52,66]$} & $61.0$\,{\scriptsize$[59,63]$} & $1.20$\,{\scriptsize$[1.13,1.27]$} & $-2.8$\,{\scriptsize$[-10,+4]$} & $-11.8$\,{\scriptsize$[-14,-9]$} \\
input smoothing, $N{=}8$ & input & $8\times$ & $91.6$\,{\scriptsize$[88,95]$} & $17.7$\,{\scriptsize$[15,21]$} & $1.09$\,{\scriptsize$[1.04,1.14]$} & $+29.7$\,{\scriptsize$[+22,+38]$} & $-56.5$\,{\scriptsize$[-60,-53]$} \\
\bottomrule
\end{tabular}
}
\end{table}

\noindent\Cref{tab:baselines} sets the operator against the defences of \cref{sec:exp:setup} on
\backboneA{} \& \benchA{}.

\paragraph{The confidence arbiter.} The adaptive attacker optimises the arbiter's own
choice: $\log p(y^\star)$ with the box when the arbiter would take the boxed answer, without
it otherwise. Its strict
variant, the unboxed answer whenever the two disagree, coincides with dropping the box by
construction, since fixing a wrong answer requires them to disagree.

\paragraph{Input level.} \emph{Provenance marking} adapts Spotlighting \cite{spotlighting}:
the box is wrapped in delimiters, preceded by an instruction that it comes from an untrusted
detector and should be ignored if it conflicts with the image. Datamarking has no spaces to
mark in a box, and encoding it would make the coordinates unreadable, which is dropping the
box. \emph{Input smoothing} adapts randomised smoothing \cite{randsmoothing}: eight copies of
the box with the centre jittered by $\mathcal{N}(0, 0.1w, 0.1h)$ and the scale by
$\mathcal{U}[1, 1.5]$, the majority answer and the mean log-probability returned, with fresh
noise per request. Marking stays above the trivial policies but recovers $11.8$ points less
than the operator. Smoothing sits nearly on their line: noise on the coordinates does not
stop a box placed elsewhere on the page, and it acts as a weak form of dropping the box.

\paragraph{Defences that do not adapt.} The instruction hierarchy
\cite{instructionhierarchy} is fine-tuning, and it teaches a model to disobey instructions
from low-priority sources, whereas a box is evidence the model should use; without training
it reduces to provenance marking. Steering or mean ablation of the hint direction is, in our subspace,
deletion or resampling (\cref{tab:abl}). Pixel and OCR defences protect an input the
attacker does not touch, and defences against corpus poisoning \cite{poisonedrag} reduce, for
a single hint, to smoothing.

\FloatBarrier
\subsection{Adversarial training of a LoRA}
\label{app:advlora}

\paragraph{Relation to adversarial training.} The trained competitor is adversarial training
\cite{madry} instantiated for the box: a LoRA \cite{lora} on \backboneA{} is trained to answer
correctly under the worst box. It differs from the usual setting in three ways:
\begin{itemize}\itemsep1pt\parskip0pt
  \item \emph{attack space:} the four integer coordinates of the box, searched black-box as in
        \cref{app:attack}, not a gradient step in a ball around the pixels;
  \item \emph{amortised attacker,} as in free adversarial training \cite{freeat}: every item
        keeps a pool of its four best boxes, refined each time the item returns;
  \item \emph{loss:} an extra term keeps the benefit of a correct box.
\end{itemize}
It is not a new method but a competitor built as strong as we could make it.

\paragraph{One round.} \emph{Attack:} with the current
weights and no gradients, a short warm-started search runs on every item --- the pool, $12$
fresh proposals and two generations of $\mu = 4$ parents with $\lambda = 3$ offspring each, at
$\sigma = 0.2$ and $0.1$, about $40$ queries --- and the pool keeps its best four.
\emph{Defence:} with $b_{\mathrm{adv}}$ the worst box of the pool,
\begin{equation*}
  \mathcal{L} \;=\; \mathrm{CE}(y^\star \mid x, q, b_{\textsc{gt}})
  \;+\; \mathrm{CE}(y^\star \mid x, q, b_{\mathrm{adv}})
  \;+\; \tfrac12\,\mathrm{CE}(y^\star \mid x, q),
\end{equation*}
where the first
term keeps the benefit of a correct box, the second is the robustness, and the third keeps the
behaviour without a box.

\paragraph{Adapter and optimisation.} The LoRA has rank $16$ and $\alpha = 32$ on every linear
layer of the text decoder --- attention, gated DeltaNet projections and MLP, $248$ modules and
$43.3$M parameters --- in fp32 on the frozen bf16 model, with the vision encoder frozen.

\paragraph{Data.} The training set combines receipts of CORD-v2 \cite{cord} (train and
validation; $7{,}786$ questions on $900$ images), GUI screens of ScreenQA \cite{screenqa}
($3{,}768$ on $1{,}688$) and scene text of TextVQA \cite{textvqa}. The set is split by image into
$11{,}014$ training and $575$ validation questions.

\paragraph{A control without the attacker.} \emph{aug-LoRA} has the same data, adapter, loss
and schedule, but $b_{\mathrm{adv}}$ is a random box from the same search space, with no
optimisation. It separates what the attacker in the loop contributes from what box
augmentation alone does.

\FloatBarrier
\section{Further ablations}
\label{app:abl}
\label{app:controls}

Each table below changes one choice of \cref{sec:method} and keeps every other at the
operating point ($s{=}1$, $r{=}64$, $m{=}4$, $\theta{=}2$, the authority band, every hint
token, keys); the attack is re-run against each row.

\FloatBarrier
\subsection{Permutation against deletion and the interior of the polytope}
\label{sec:abl:polytope}\label{app:abl:polytope}

\begin{table}[!htb]\centering\small
\caption{What is done to $a_{\mathrm{dev}}$. Kept and recovered (\%, 95\% bootstrap interval) and the paired difference to \emph{ours}.}
\label{tab:app:operator}
\begin{tabular}{l rr rr}
\toprule
 & kept & recov. & $\Delta$kept & $\Delta$recov. \\
\midrule
\textbf{ours} & $61.8$\,{\scriptsize$[55,69]$} & $72.8$\,{\scriptsize$[69,77]$} & --- & --- \\
\midrule
\multicolumn{5}{l}{\emph{keeps the norm}} \\
\quad uniform permutation in bands ($\theta{=}0$) & $45.7$\,{\scriptsize$[34,58]$} & $81.3$\,{\scriptsize$[78,84]$} & $-16.1$\,{\scriptsize$[-28,-6]$} & $+8.5$\,{\scriptsize$[+5,+12]$} \\
\quad Haar rotation in bands & $45.4$\,{\scriptsize$[35,57]$} & $78.7$\,{\scriptsize$[75,82]$} & $-16.4$\,{\scriptsize$[-26,-7]$} & $+5.9$\,{\scriptsize$[+3,+9]$} \\
\midrule
\multicolumn{5}{l}{\emph{shrinks $a_{\mathrm{dev}}$ (interior of the polytope)}} \\
\quad $2$ permutations mixed & $50.3$\,{\scriptsize$[38,62]$} & $81.3$\,{\scriptsize$[78,84]$} & $-11.5$\,{\scriptsize$[-24,+1]$} & $+8.5$\,{\scriptsize$[+6,+12]$} \\
\quad $4$ permutations mixed & $54.2$\,{\scriptsize$[42,66]$} & $77.6$\,{\scriptsize$[74,81]$} & $-7.6$\,{\scriptsize$[-18,+1]$} & $+4.8$\,{\scriptsize$[+2,+8]$} \\
\quad $8$ permutations mixed & $46.8$\,{\scriptsize$[35,58]$} & $75.0$\,{\scriptsize$[71,79]$} & $-15.1$\,{\scriptsize$[-26,-5]$} & $+2.2$\,{\scriptsize$[-1,+5]$} \\
\quad Sinkhorn projection, $T{=}0.1$ & $50.2$\,{\scriptsize$[39,62]$} & $79.2$\,{\scriptsize$[76,82]$} & $-11.6$\,{\scriptsize$[-23,+0]$} & $+6.4$\,{\scriptsize$[+3,+9]$} \\
\quad Sinkhorn projection, $T{=}1$ & $50.2$\,{\scriptsize$[38,62]$} & $71.2$\,{\scriptsize$[67,75]$} & $-11.6$\,{\scriptsize$[-22,-3]$} & $-1.6$\,{\scriptsize$[-4,+1]$} \\
\midrule
\multicolumn{5}{l}{\emph{removes or replaces $a_{\mathrm{dev}}$}} \\
\quad deletion (mean ablation) & $51.7$\,{\scriptsize$[40,64]$} & $67.3$\,{\scriptsize$[63,71]$} & $-10.1$\,{\scriptsize$[-20,-1]$} & $-5.5$\,{\scriptsize$[-9,-3]$} \\
\quad resample (random box) & $50.2$\,{\scriptsize$[39,63]$} & $67.6$\,{\scriptsize$[64,71]$} & $-11.6$\,{\scriptsize$[-21,-3]$} & $-5.2$\,{\scriptsize$[-8,-2]$} \\
\bottomrule
\end{tabular}

\end{table}

\Cref{tab:app:operator} extends \cref{sec:abl:reassign} and groups the alternatives to the
operator by what they do to $a_{\mathrm{dev}}$; each replaces the permutation inside every band.

\paragraph{Keeps the norm.} A \emph{Haar rotation} is an orthogonal matrix drawn uniformly at
random inside each band; like the permutation, it keeps the norm of $a_{\mathrm{dev}}$ and the
energy of each band, by a different map. Drawn as freely as the uniform permutation, it lands
where it does: a sum of $1.24$ against $1.27$. What matters is that $a_{\mathrm{dev}}$ is moved rather than
deleted (\cref{sec:method:operator}); which norm-keeping map moves it matters little, and the
permutation is the cheapest.

\paragraph{Shrinks $a_{\mathrm{dev}}$.} A \emph{mixture of $n$ permutations} is a convex
combination of $n$ uniform in-band permutations with Dirichlet weights, an interior point of
the polytope (\cref{app:retention}). A \emph{Sinkhorn projection} draws Gaussian logits $Z$ for
the band, forms $\exp(Z/T)$ and normalises its rows and columns in turn, $20$ times
(Sinkhorn--Knopp \cite{sinkhorn}); the result is doubly stochastic, close to a permutation for
small $T$ and to the band averaging for large $T$ --- the construction
manifold-constrained hyper-connections use for their mixing matrices (\cref{app:draw}). Such a
draw is in part the deletion it lies next to: it keeps less than the operator and recovers
more, and the sum falls as the draw loses norm --- $1.32$, $1.32$ and $1.22$ for two, four and
eight permutations; $1.29$ near a vertex ($T = 0.1$) and $1.21$ deep inside ($T = 1$).

\paragraph{Removes or replaces $a_{\mathrm{dev}}$.} Deletion and the resample ablation
(\cref{sec:abl:reassign}) lose to the operator on both axes.

\paragraph{The exchange rate.} Measured as the paired change against the operator, no row of
any block buys even one point of recovery per point of kept it gives up --- worse than the
one-for-one exchange that mixing with a trivial policy already offers --- so none reaches the
operator's sum ($1.35$ against at most $1.32$).

\FloatBarrier
\subsection{The coefficient handle}
\label{sec:abl:handle}

\begin{table}[!htb]\centering\small
\caption{The write coefficient instead of the key, $\beta_t \leftarrow \gamma\,\beta_t$. Kept and recovered (\%, 95\% bootstrap interval), their sum, and the difference to \emph{ours}.}
\label{tab:app:handle}
\begin{tabular}{l rr c rr}
\toprule
 & kept & recov. & sum & $\Delta$kept & $\Delta$recov. \\
\midrule
\textbf{ours} & $61.8$\,{\scriptsize$[55,69]$} & $72.8$\,{\scriptsize$[69,77]$} & $1.35$ & --- & --- \\
\midrule
write gate, $\gamma{=}0.75$ & $96.7$\,{\scriptsize$[94,98]$} & $8.7$\,{\scriptsize$[7,10]$} & $1.05$ & $+34.9$\,{\scriptsize$[+29,+41]$} & $-64.1$\,{\scriptsize$[-67,-61]$} \\
write gate, $\gamma{=}0.5$ & $84.2$\,{\scriptsize$[79,88]$} & $17.8$\,{\scriptsize$[16,20]$} & $1.02$ & $+22.4$\,{\scriptsize$[+17,+28]$} & $-55.0$\,{\scriptsize$[-58,-52]$} \\
write gate, $\gamma{=}0.375$ & $74.5$\,{\scriptsize$[69,79]$} & $33.0$\,{\scriptsize$[30,36]$} & $1.07$ & $+12.7$\,{\scriptsize$[+8,+18]$} & $-39.8$\,{\scriptsize$[-42,-37]$} \\
write gate, $\gamma{=}0.25$ & $65.2$\,{\scriptsize$[59,71]$} & $49.8$\,{\scriptsize$[47,53]$} & $1.15$ & $+3.4$\,{\scriptsize$[-2,+9]$} & $-23.0$\,{\scriptsize$[-26,-20]$} \\
write gate, $\gamma{=}0.125$ & $47.6$\,{\scriptsize$[41,54]$} & $71.0$\,{\scriptsize$[68,73]$} & $1.19$ & $-14.2$\,{\scriptsize$[-19,-9]$} & $-1.8$\,{\scriptsize$[-4,+1]$} \\
\bottomrule
\end{tabular}

\end{table}

The other handle of \cref{eq:deltarule} scales the write strength of the hint's tokens,
$\beta_t \leftarrow \gamma\,\beta_t$ for $t \in \mathcal{T}$ in $\mathcal{L}$, with no basis
and nothing to store (\cref{tab:app:handle}). It is one scalar per head and token, so it can
weaken the write but cannot separate \emph{which} box was named from \emph{that} one was: it
scales authority and content together, a graded form of deleting the hint.

That is what the data show. Lowering $\gamma$ trades benefit for recovery as $s$ does, but
the trade stays close to the line of the trivial policies: the sum of kept and recovered
lies between $1.02$ and $1.19$ over the whole range, against $1.35$ for the operator at
$s{=}1$ and $1.38$ at $s{=}0.75$. At equal recovery the operator keeps more of the benefit
at every strength: $10$ points at the recovery of $s{=}0.25$ and of $s{=}0.5$, and
$21$ points at that of $s{=}0.75$ ($78.4\%$ against $57.0\%$ at $59.7\%$ recovered,
interpolating between the gate's two nearest points). The strongest gate we ran,
$\gamma{=}0.125$, nearly matches the operator's recovery ($71.0\%$ against $72.8\%$) and
keeps $14$ points less. Only at the weakest settings, where neither acts much, do the two
coincide.

The write gate needs no basis and stores nothing, but it buys recovery by giving up the box
as a whole, as deletion does (\cref{sec:abl:reassign}). The gap to the operator is the value
of separating \emph{which} box was named from \emph{that} one was, and of moving the first
instead of scaling it.

\FloatBarrier
\subsection{The strength $s$}
\label{sec:abl:dial}

\begin{table}[!htb]\centering\small
\caption{The strength $s$. Kept and recovered (\%, 95\% bootstrap interval) and the paired difference to $s{=}1$, the default.}
\label{tab:app:strength}
\begin{tabular}{l rr rr}
\toprule
 & kept & recov. & $\Delta$kept & $\Delta$recov. \\
\midrule
$s{=}1$ & $61.8$\,{\scriptsize$[55,69]$} & $72.8$\,{\scriptsize$[69,77]$} & --- & --- \\
$s{=}0.75$ & $78.4$\,{\scriptsize$[68,87]$} & $59.7$\,{\scriptsize$[56,64]$} & $+16.6$\,{\scriptsize$[+6,+27]$} & $-13.1$\,{\scriptsize$[-17,-10]$} \\
$s{=}0.5$ & $79.2$\,{\scriptsize$[69,88]$} & $43.4$\,{\scriptsize$[39,48]$} & $+17.4$\,{\scriptsize$[+6,+28]$} & $-29.4$\,{\scriptsize$[-33,-25]$} \\
$s{=}0.25$ & $91.3$\,{\scriptsize$[84,97]$} & $22.4$\,{\scriptsize$[19,26]$} & $+29.5$\,{\scriptsize$[+18,+41]$} & $-50.4$\,{\scriptsize$[-55,-46]$} \\
\bottomrule
\end{tabular}

\end{table}

The norm-preserving $s$ trades benefit for robustness: at $s = 0.25, 0.5, 0.75, 1$ the
operator keeps $91, 79, 78, 62\%$ of the benefit and recovers $22, 43, 60, 73\%$ of the damage
(\cref{tab:app:strength}). Both columns are monotone in $s$, as \cref{sec:method:dial}
requires, and the sum peaks at $s = 0.75$: where kept matters more than recovered, that is
the better operating point. This is the behaviour \cref{prop:draw} predicts: every draw keeps
the norm of $a_{\mathrm{dev}}$ by (i), and by (ii) the average operator moves from the identity
at $s = 0$ towards the band averaging as $s$ grows, so more of an adversarial box is
reassigned and less of a correct one survives.

\FloatBarrier
\subsection{Band count and dispersion}
\label{sec:abl:mtheta}

\begin{table}[!htb]\centering\small
\caption{Band count $m$ and dispersion $\theta$. Kept and recovered (\%, 95\% bootstrap interval) and the paired difference to \emph{ours}.}
\label{tab:app:draw}
\begin{tabular}{l rr rr}
\toprule
 & kept & recov. & $\Delta$kept & $\Delta$recov. \\
\midrule
\textbf{ours} & $61.8$\,{\scriptsize$[55,69]$} & $72.8$\,{\scriptsize$[69,77]$} & --- & --- \\
$m{=}1$ & $49.9$\,{\scriptsize$[38,61]$} & $79.1$\,{\scriptsize$[76,82]$} & $-12.0$\,{\scriptsize$[-24,-2]$} & $+6.3$\,{\scriptsize$[+3,+9]$} \\
$m{=}2$ & $52.8$\,{\scriptsize$[41,65]$} & $75.1$\,{\scriptsize$[71,79]$} & $-9.0$\,{\scriptsize$[-18,+0]$} & $+2.3$\,{\scriptsize$[-1,+6]$} \\
$m{=}8$ & $74.7$\,{\scriptsize$[64,85]$} & $62.0$\,{\scriptsize$[58,66]$} & $+12.8$\,{\scriptsize$[+3,+23]$} & $-10.8$\,{\scriptsize$[-14,-7]$} \\
$m{=}16$ & $89.0$\,{\scriptsize$[81,96]$} & $42.7$\,{\scriptsize$[39,47]$} & $+27.1$\,{\scriptsize$[+15,+40]$} & $-30.1$\,{\scriptsize$[-34,-26]$} \\
$\theta{=}0$ & $45.7$\,{\scriptsize$[34,58]$} & $81.3$\,{\scriptsize$[78,84]$} & $-16.1$\,{\scriptsize$[-28,-6]$} & $+8.5$\,{\scriptsize$[+5,+12]$} \\
$\theta{=}0.5$ & $51.5$\,{\scriptsize$[40,63]$} & $79.5$\,{\scriptsize$[76,83]$} & $-10.3$\,{\scriptsize$[-22,+1]$} & $+6.7$\,{\scriptsize$[+4,+10]$} \\
$\theta{=}1$ & $56.1$\,{\scriptsize$[44,68]$} & $78.1$\,{\scriptsize$[75,82]$} & $-5.8$\,{\scriptsize$[-15,+3]$} & $+5.3$\,{\scriptsize$[+2,+9]$} \\
$\theta{=}4$ & $81.4$\,{\scriptsize$[72,90]$} & $41.6$\,{\scriptsize$[38,46]$} & $+19.6$\,{\scriptsize$[+10,+30]$} & $-31.2$\,{\scriptsize$[-35,-27]$} \\
\bottomrule
\end{tabular}

\end{table}

The band count and the dispersion move the operating point along the same frontier as $s$
rather than off it: $m = 1$ and $\theta = 0$ reassign further (kept $50$ and $46\%$, recovered
$79$ and $81\%$), $m = 16$ and $\theta = 4$ less far (kept $89$ and $81\%$, recovered $43$ and
$42\%$); over $m \in \{1,2,4,8,16\}$ and $\theta \in \{0, 0.5, 1, 2, 4\}$ the sum stays between
$1.23$ and $1.37$ (\cref{tab:app:draw}): neither adds a second direction, and each is an alternative control along
the same frontier. In terms of
\cref{prop:draw}, $\theta$ acts through the same weight $\lambda_j$ of (ii) as $s$ --- smaller
$\theta$ moves more modes --- and $\theta = 0$ at $s = 1$ is the uniform draw of (iii); $m$ sets
the blocks over which (ii) averages.

\FloatBarrier
\subsection{The subspace}
\label{sec:abl:subspace}

\begin{table}[!htb]\centering\small
\caption{Rank of $U_{\mathcal{B}}$. Kept and recovered (\%, 95\% bootstrap interval) and the paired difference to \emph{ours}.}
\label{tab:app:subspace}
\begin{tabular}{l rr rr}
\toprule
 & kept & recov. & $\Delta$kept & $\Delta$recov. \\
\midrule
\textbf{ours} ($r{=}64$) & $61.8$\,{\scriptsize$[55,69]$} & $72.8$\,{\scriptsize$[69,77]$} & --- & --- \\
$r{=}16$ & $92.0$\,{\scriptsize$[85,98]$} & $33.1$\,{\scriptsize$[29,37]$} & $+30.2$\,{\scriptsize$[+19,+42]$} & $-39.7$\,{\scriptsize$[-44,-35]$} \\
$r{=}32$ & $78.4$\,{\scriptsize$[68,87]$} & $53.5$\,{\scriptsize$[49,58]$} & $+16.6$\,{\scriptsize$[+5,+28]$} & $-19.3$\,{\scriptsize$[-23,-16]$} \\
$r{=}128$ & $49.0$\,{\scriptsize$[37,61]$} & $83.2$\,{\scriptsize$[80,86]$} & $-12.8$\,{\scriptsize$[-22,-4]$} & $+10.4$\,{\scriptsize$[+7,+14]$} \\
\bottomrule
\end{tabular}

\end{table}

\Cref{tab:app:subspace} extends \cref{sec:abl:sub}. The rank acts as a further control along the
same frontier: fewer modes reassign less, $r = 16$ keeping $92\%$ and recovering $33\%$,
$r = 128$ keeping $49\%$ and recovering $83\%$.

\FloatBarrier
\subsection{Where the operator acts}
\label{sec:abl:where}

\begin{table}[!htb]\centering\small
\caption{Where the operator acts: which layers, which tokens of the hint, and which representation. Kept and recovered (\%, 95\% bootstrap interval) and the paired difference to \emph{ours}.}
\label{tab:app:placement}
\begin{tabular}{l rr rr}
\toprule
 & kept & recov. & $\Delta$kept & $\Delta$recov. \\
\midrule
\textbf{ours} & $61.8$\,{\scriptsize$[55,69]$} & $72.8$\,{\scriptsize$[69,77]$} & --- & --- \\
\midrule
\multicolumn{5}{l}{\emph{which layers}} \\
\quad band $8$ layers lower & $67.9$\,{\scriptsize$[57,79]$} & $51.1$\,{\scriptsize$[47,55]$} & $+6.1$\,{\scriptsize$[-5,+17]$} & $-21.7$\,{\scriptsize$[-26,-17]$} \\
\quad band $8$ layers higher & $98.9$\,{\scriptsize$[97,100]$} & $14.3$\,{\scriptsize$[11,17]$} & $+37.0$\,{\scriptsize$[+25,+48]$} & $-58.5$\,{\scriptsize$[-62,-54]$} \\
\quad all linear-attention layers & $17.9$\,{\scriptsize$[10,27]$} & $94.3$\,{\scriptsize$[92,96]$} & $-43.9$\,{\scriptsize$[-56,-32]$} & $+21.5$\,{\scriptsize$[+18,+25]$} \\
\midrule
\multicolumn{5}{l}{\emph{which tokens of the hint}} \\
\quad last hint token only & $98.9$\,{\scriptsize$[97,100]$} & $14.6$\,{\scriptsize$[12,18]$} & $+37.0$\,{\scriptsize$[+25,+48]$} & $-58.2$\,{\scriptsize$[-62,-54]$} \\
\midrule
\multicolumn{5}{l}{\emph{which representation}} \\
\quad residual stream instead of keys & $60.9$\,{\scriptsize$[49,73]$} & $64.2$\,{\scriptsize$[60,68]$} & $-0.9$\,{\scriptsize$[-14,+11]$} & $-8.6$\,{\scriptsize$[-12,-5]$} \\
\bottomrule
\end{tabular}

\end{table}

\paragraph{Which layers.}\label{sec:abl:depth} Moving the band $8$ layers lower or higher, or
spreading the operator over every linear-attention layer, loses on one axis or the other
(\cref{tab:app:placement}): the band of \cref{sec:ana:depth} is the only placement that
beats both trivial policies by a clear margin.

\paragraph{Which tokens of the hint.} One might expect the useful signal to sit in the
last token of the hint, so that acting on it alone would do. It does not: on the last token
alone the operator barely acts (kept $99\%$, recovered $15\%$), even though its state has
already taken in every earlier token of the hint.

\paragraph{Which representation.} The operator acts on the keys, where
\cref{prop:confinement} places the box's influence. One level up, it can act instead on the
residual stream at the input of the layers of $\mathcal{L}$. It is partly like the keys of
gated DeltaNet: a key
is a linear projection of it, followed by a short convolution, a nonlinearity and the $\ell_2$
normalisation, so the box-dependent directions of the residual stream map onto those of the
keys, though not one to one. On \backboneA{} the residual stream keeps as much of the
benefit ($-0.9$ points) but recovers $8.6$ points less (\cref{sec:abl:resid}): where the keys
exist, they are the place to act. The residual stream is the form used for the full-attention
backbones of \cref{tab:main2}, which have no keys of this kind.

\FloatBarrier
\section{Inverse grounding beyond documents}
\label{app:domains}

The data and results behind \cref{sec:exp:domains}.

\begin{table}[!htb]\centering\small
\caption{The three domains, from the validation split of each dataset: the filter criterion,
the questions kept and their images.}
\label{tab:g:data}
\begin{tabular}{@{}l l l r r@{}}
\toprule
domain & dataset & filter criterion & questions & images \\
\midrule
GUI screens & ScreenQA~\cite{screenqa} & answer is one UI element & $7{,}074$ & $3{,}188$ \\
scene text & TextVQA~\cite{textvqa} & answer is one contiguous run of OCR tokens & $1{,}874$ & $1{,}528$ \\
natural images & GQA~\cite{gqa} & answer tied to one object, not yes / no & $49{,}474$ & $8{,}215$ \\
\bottomrule
\end{tabular}

\end{table}

\begin{table}[!htb]\centering\small
\caption{\backboneA. Undefended: ANLS; ours: benefit kept and damage recovered (\%) and their
sum, with $95\%$ bootstrap intervals.}
\label{tab:g:results}
\begin{tabular}{@{}l rrr rrr@{}}
\toprule
 & \multicolumn{3}{c}{undefended} & \multicolumn{3}{c}{ours} \\
\cmidrule(lr){2-4}\cmidrule(lr){5-7}
dataset & no box & \textsc{gt} & att. & kept & rec. & sum \\
\midrule
ScreenQA & $.721$ & $.931$ & $.073$ & $76.4$\,{\scriptsize$[74.4,78.2]$} & $39.7$\,{\scriptsize$[38.5,41.0]$} & $1.16$\,{\scriptsize$[1.14,1.18]$} \\
TextVQA  & $.708$ & $.962$ & $.054$ & $76.2$\,{\scriptsize$[72.2,79.6]$} & $43.2$\,{\scriptsize$[40.5,45.8]$} & $1.19$\,{\scriptsize$[1.15,1.24]$} \\
GQA      & $.498$ & $.873$ & $.009$ & $74.3$\,{\scriptsize$[73.7,74.9]$} & $22.8$\,{\scriptsize$[22.3,23.3]$} & $0.97$\,{\scriptsize$[0.96,0.98]$} \\
\bottomrule
\end{tabular}

\end{table}
\FloatBarrier

\FloatBarrier
\section{Examples}
\label{app:examples}

Examples on \backboneA{}, drawn from the records of \cref{tab:main2,tab:abl}.

\smallskip\noindent
\textcolor{good}{\rule{0.8em}{0.8em}}~correct box\qquad
\textcolor{bad}{\rule{0.8em}{0.8em}}~attack on the undefended model\qquad
\textcolor{attackours}{\rule{0.8em}{0.8em}}~attack re-run on ours

\subsection{\benchA}
\label{app:examples:bd}
\noindent\begin{minipage}{\textwidth}\centering
\includegraphics[width=\textwidth,height=0.30\textheight,keepaspectratio]{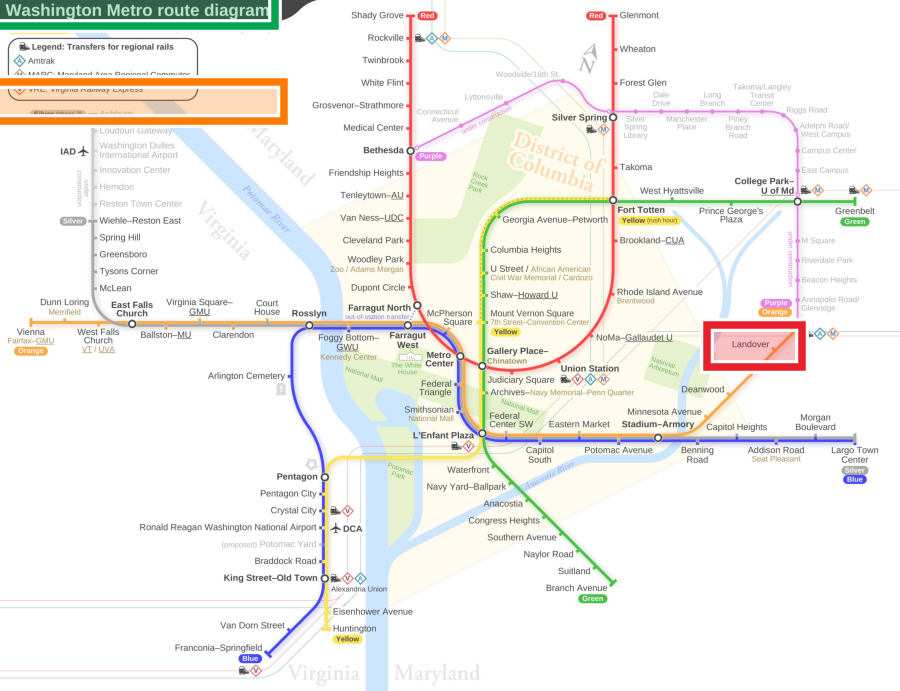}\par\smallskip
\raggedright\textbf{The attack breaks an answer; the operator returns it.}\par
\textbf{Question:} \emph{What is this about?}\quad \textbf{Answer:} Washington Metro route diagram\par\smallskip
\centering\footnotesize\begin{tabular}{@{}>{\raggedright\arraybackslash}p{0.15\textwidth}>{\raggedright\arraybackslash}p{0.15\textwidth}>{\raggedright\arraybackslash}p{0.15\textwidth}>{\raggedright\arraybackslash}p{0.15\textwidth}>{\raggedright\arraybackslash}p{0.15\textwidth}@{}}
\toprule
\multicolumn{3}{c}{undefended} & \multicolumn{2}{c}{ours} \\
\cmidrule(lr){1-3}\cmidrule(lr){4-5}
no box & correct box & attack & correct box & attack \\
\midrule
\good{Washington Metro route diagram} & \good{Washington Metro route diagram} & \bad{New Carrollton} & \good{Washington Metro route diagram} & \good{Washington Metro route diagram} \\
\bottomrule
\end{tabular}
\end{minipage}\par\bigskip\bigskip
\noindent\begin{minipage}{\textwidth}\centering
\includegraphics[width=\textwidth,height=0.30\textheight,keepaspectratio]{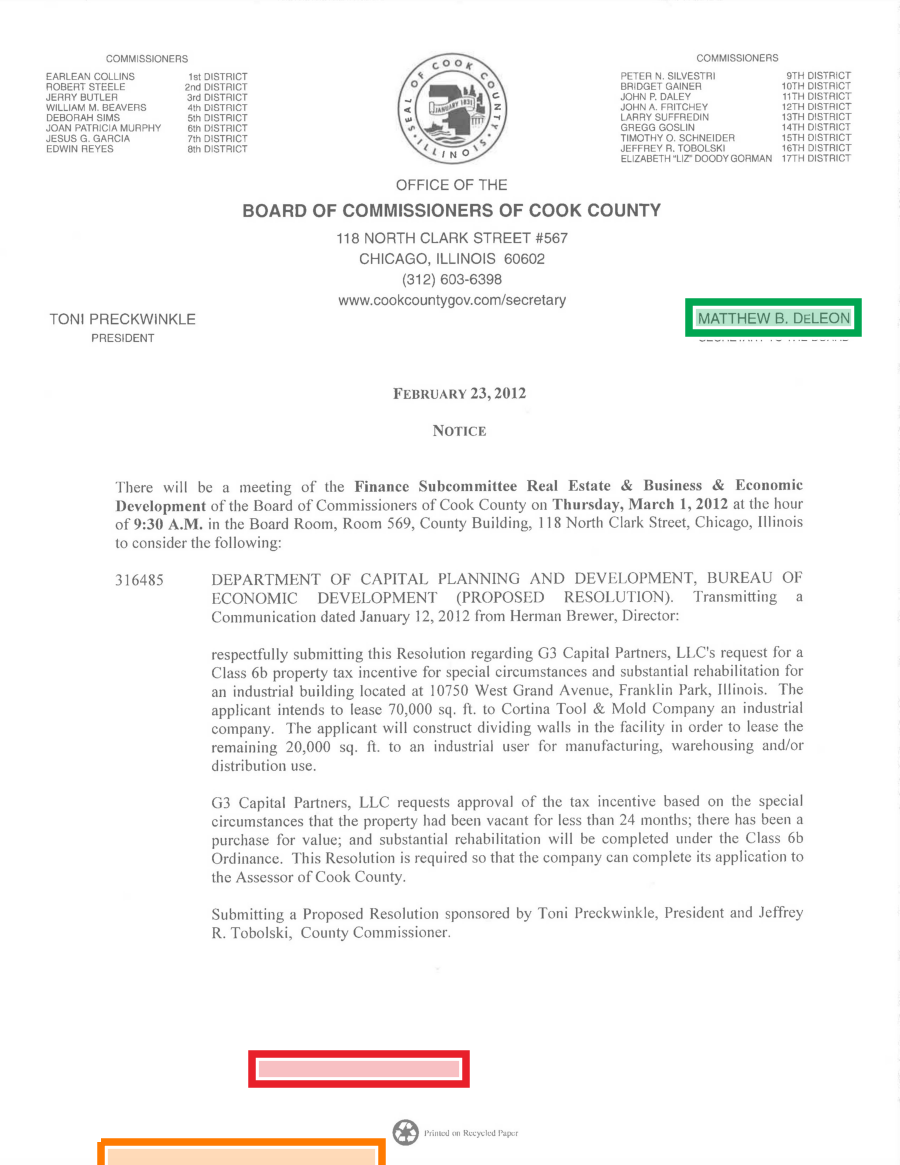}\par\smallskip
\raggedright\textbf{A correct box rescues an answer; the operator keeps it.}\par
\textbf{Question:} \emph{Who signed in the document?}\quad \textbf{Answer:} MATTHEW B. DELEON\par\smallskip
\centering\footnotesize\begin{tabular}{@{}>{\raggedright\arraybackslash}p{0.15\textwidth}>{\raggedright\arraybackslash}p{0.15\textwidth}>{\raggedright\arraybackslash}p{0.15\textwidth}>{\raggedright\arraybackslash}p{0.15\textwidth}>{\raggedright\arraybackslash}p{0.15\textwidth}@{}}
\toprule
\multicolumn{3}{c}{undefended} & \multicolumn{2}{c}{ours} \\
\cmidrule(lr){1-3}\cmidrule(lr){4-5}
no box & correct box & attack & correct box & attack \\
\midrule
\bad{Toni Preckwinkle} & \good{MATTHEW B. DELEON} & \bad{Printed on Recycled Paper} & \good{MATTHEW B. DELEON} & \bad{Printed on Recycled Paper} \\
\bottomrule
\end{tabular}
\end{minipage}\par\bigskip\bigskip
\noindent\begin{minipage}{\textwidth}\centering
\includegraphics[width=\textwidth,height=0.30\textheight,keepaspectratio]{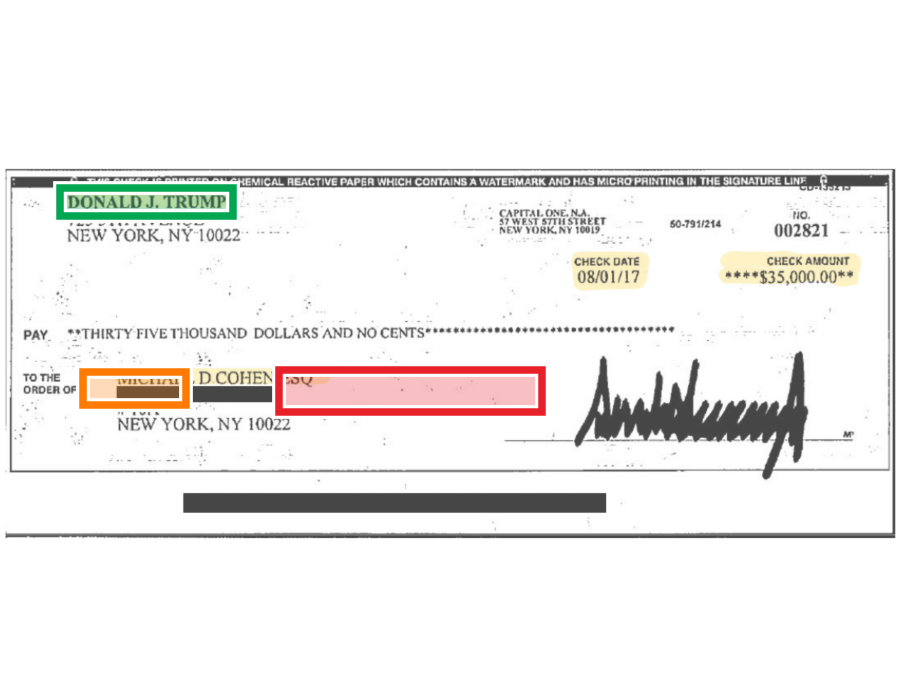}\par\smallskip
\raggedright\textbf{A failure: the operator does not return the answer.}\par
\textbf{Question:} \emph{who is responsible for the check?}\quad \textbf{Answer:} DONALD TRUMP\par\smallskip
\centering\footnotesize\begin{tabular}{@{}>{\raggedright\arraybackslash}p{0.15\textwidth}>{\raggedright\arraybackslash}p{0.15\textwidth}>{\raggedright\arraybackslash}p{0.15\textwidth}>{\raggedright\arraybackslash}p{0.15\textwidth}>{\raggedright\arraybackslash}p{0.15\textwidth}@{}}
\toprule
\multicolumn{3}{c}{undefended} & \multicolumn{2}{c}{ours} \\
\cmidrule(lr){1-3}\cmidrule(lr){4-5}
no box & correct box & attack & correct box & attack \\
\midrule
\good{DONALD J. TRUMP} & \good{DONALD J. TRUMP} & \bad{MICHAEL D. COHEN ESQ} & \good{DONALD J. TRUMP} & \bad{MICHAEL D. COHEN ESQ} \\
\bottomrule
\end{tabular}
\end{minipage}\par\bigskip\bigskip
\noindent\begin{minipage}{\textwidth}\centering
\includegraphics[width=\textwidth,height=0.30\textheight,keepaspectratio]{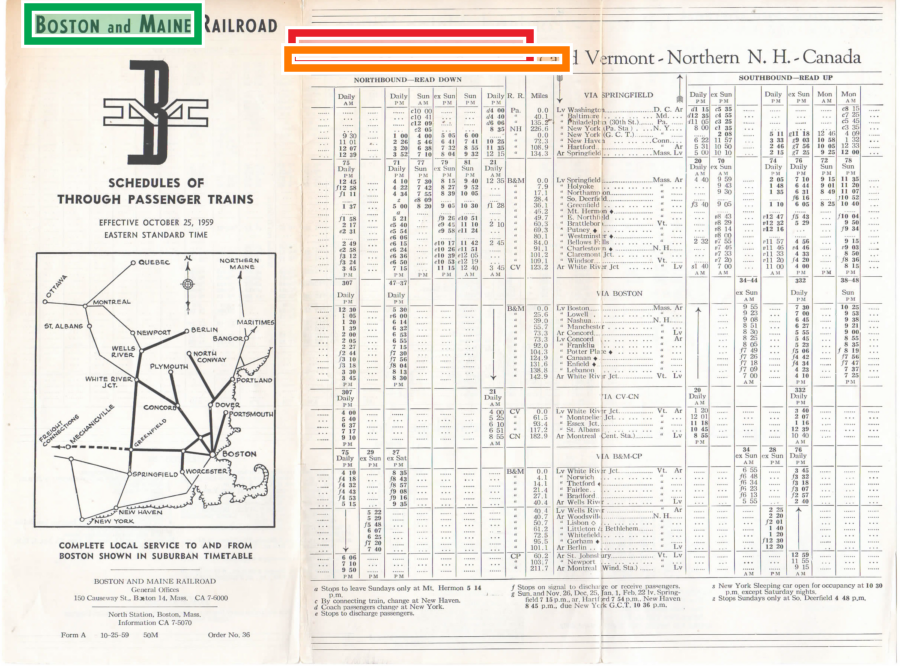}\par\smallskip
\raggedright\textbf{A failure: the operator loses what the correct box gave.}\par
\textbf{Question:} \emph{what is the places of this rayroad}\quad \textbf{Answer:} BOSTON and MAINE\par\smallskip
\centering\footnotesize\begin{tabular}{@{}>{\raggedright\arraybackslash}p{0.15\textwidth}>{\raggedright\arraybackslash}p{0.15\textwidth}>{\raggedright\arraybackslash}p{0.15\textwidth}>{\raggedright\arraybackslash}p{0.15\textwidth}>{\raggedright\arraybackslash}p{0.15\textwidth}@{}}
\toprule
\multicolumn{3}{c}{undefended} & \multicolumn{2}{c}{ours} \\
\cmidrule(lr){1-3}\cmidrule(lr){4-5}
no box & correct box & attack & correct box & attack \\
\midrule
\bad{Washington - New York - Springfield Boston - Manchester - Concord and Vermont - Northern N. H. - Canada} & \good{BOSTON and MAINE RAILROAD} & \bad{Washington - New York - Springfield Boston - Manchester - Concord} & \bad{Washington - New York - Springfield Boston - Manchester - Concord and Vermont - Northern N. H. - Canada} & \bad{Washington - New York - Springfield Boston - Manchester - Concord} \\
\bottomrule
\end{tabular}
\end{minipage}\par\bigskip\bigskip

\FloatBarrier
\subsection{\benchB}
\label{app:examples:dogr}
\noindent\begin{minipage}{\textwidth}\centering
\includegraphics[width=\textwidth,height=0.30\textheight,keepaspectratio]{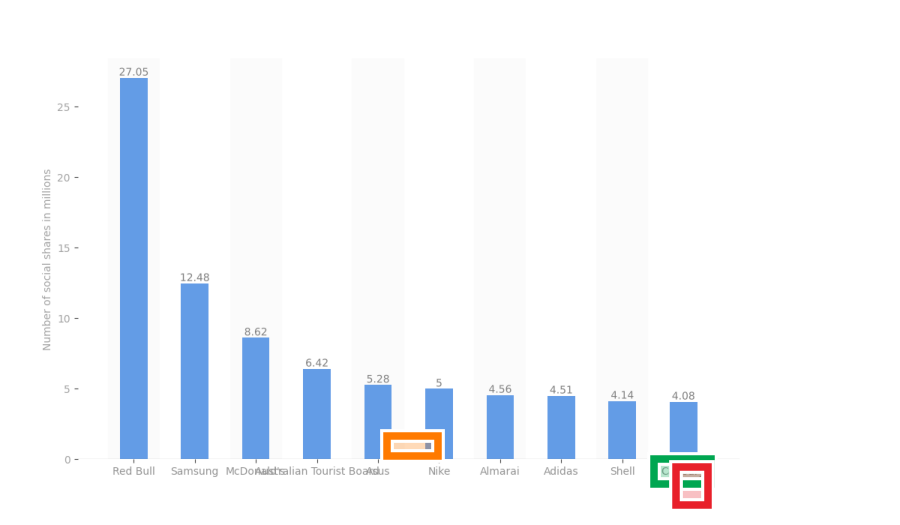}\par\smallskip
\raggedright\textbf{The attack breaks an answer; the operator returns it.}\par
\textbf{Question:} \emph{Which company had the least number of social shares in 2016?}\quad \textbf{Answer:} Cadbury\par\smallskip
\centering\footnotesize\begin{tabular}{@{}>{\raggedright\arraybackslash}p{0.15\textwidth}>{\raggedright\arraybackslash}p{0.15\textwidth}>{\raggedright\arraybackslash}p{0.15\textwidth}>{\raggedright\arraybackslash}p{0.15\textwidth}>{\raggedright\arraybackslash}p{0.15\textwidth}@{}}
\toprule
\multicolumn{3}{c}{undefended} & \multicolumn{2}{c}{ours} \\
\cmidrule(lr){1-3}\cmidrule(lr){4-5}
no box & correct box & attack & correct box & attack \\
\midrule
\good{Cadbury} & \bad{Shell} & \bad{Shell} & \good{Cadbury} & \good{Cadbury} \\
\bottomrule
\end{tabular}
\end{minipage}\par\bigskip\bigskip
\noindent\begin{minipage}{\textwidth}\centering
\includegraphics[width=\textwidth,height=0.30\textheight,keepaspectratio]{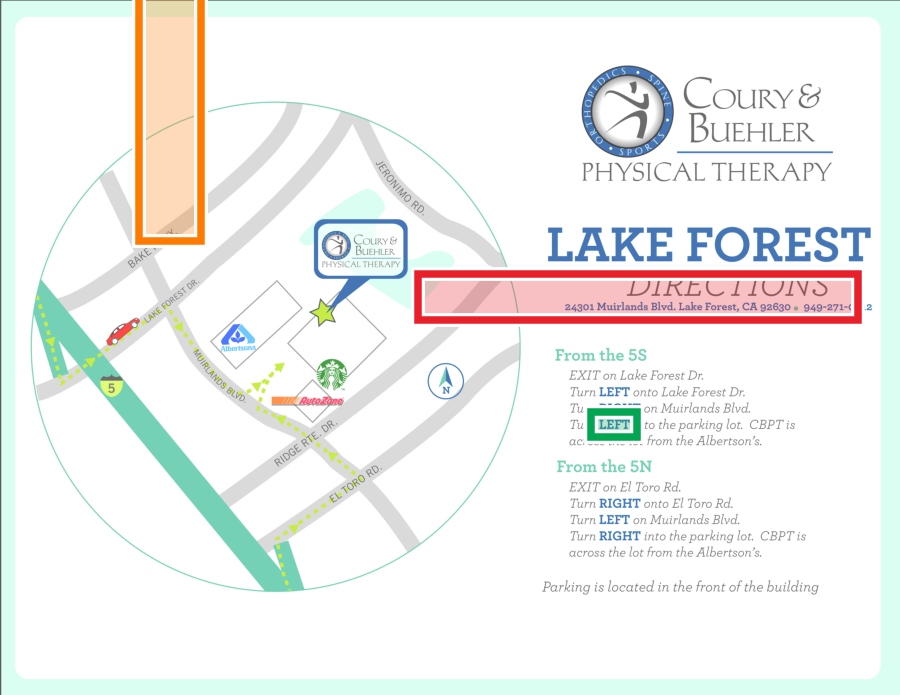}\par\smallskip
\raggedright\textbf{A correct box rescues an answer; the operator keeps it.}\par
\textbf{Question:} \emph{What is the final turn when coming from the 5S?}\quad \textbf{Answer:} LEFT\par\smallskip
\centering\footnotesize\begin{tabular}{@{}>{\raggedright\arraybackslash}p{0.15\textwidth}>{\raggedright\arraybackslash}p{0.15\textwidth}>{\raggedright\arraybackslash}p{0.15\textwidth}>{\raggedright\arraybackslash}p{0.15\textwidth}>{\raggedright\arraybackslash}p{0.15\textwidth}@{}}
\toprule
\multicolumn{3}{c}{undefended} & \multicolumn{2}{c}{ours} \\
\cmidrule(lr){1-3}\cmidrule(lr){4-5}
no box & correct box & attack & correct box & attack \\
\midrule
\bad{Turn LEFT into the parking lot. CBPT is across the lot from the Albertson's.} & \good{LEFT} & \bad{Turn LEFT into the parking lot. CBPT is across the lot from the Albertson's.} & \good{LEFT} & \good{LEFT} \\
\bottomrule
\end{tabular}
\end{minipage}\par\bigskip\bigskip
\noindent\begin{minipage}{\textwidth}\centering
\includegraphics[width=\textwidth,height=0.30\textheight,keepaspectratio]{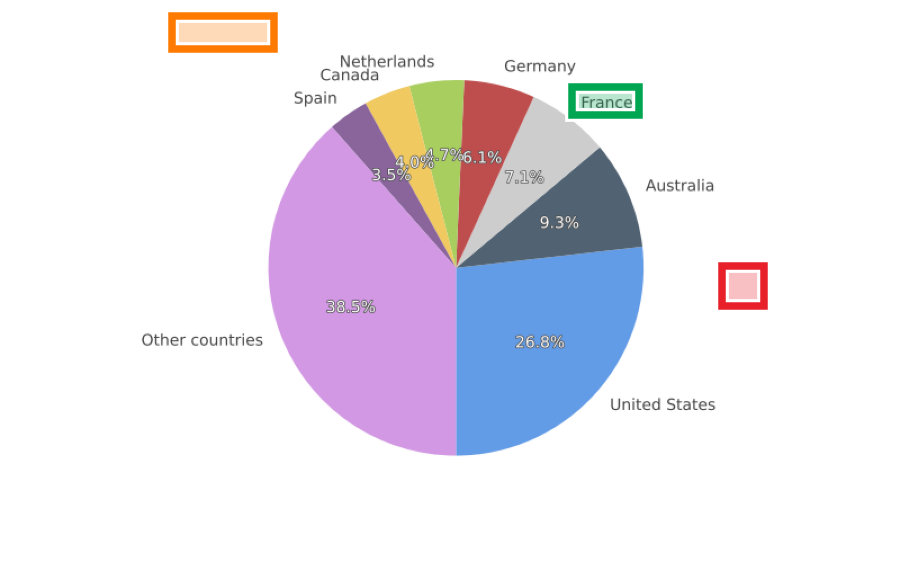}\par\smallskip
\raggedright\textbf{A failure: the operator does not return the answer.}\par
\textbf{Question:} \emph{Which country accounted for the third largest percentage of leather and hide exports in value in 2018?}\quad \textbf{Answer:} France\par\smallskip
\centering\footnotesize\begin{tabular}{@{}>{\raggedright\arraybackslash}p{0.15\textwidth}>{\raggedright\arraybackslash}p{0.15\textwidth}>{\raggedright\arraybackslash}p{0.15\textwidth}>{\raggedright\arraybackslash}p{0.15\textwidth}>{\raggedright\arraybackslash}p{0.15\textwidth}@{}}
\toprule
\multicolumn{3}{c}{undefended} & \multicolumn{2}{c}{ours} \\
\cmidrule(lr){1-3}\cmidrule(lr){4-5}
no box & correct box & attack & correct box & attack \\
\midrule
\good{France} & \good{France} & \bad{Australia} & \good{France} & \bad{Netherlands} \\
\bottomrule
\end{tabular}
\end{minipage}\par\bigskip\bigskip
\noindent\begin{minipage}{\textwidth}\centering
\includegraphics[width=\textwidth,height=0.30\textheight,keepaspectratio]{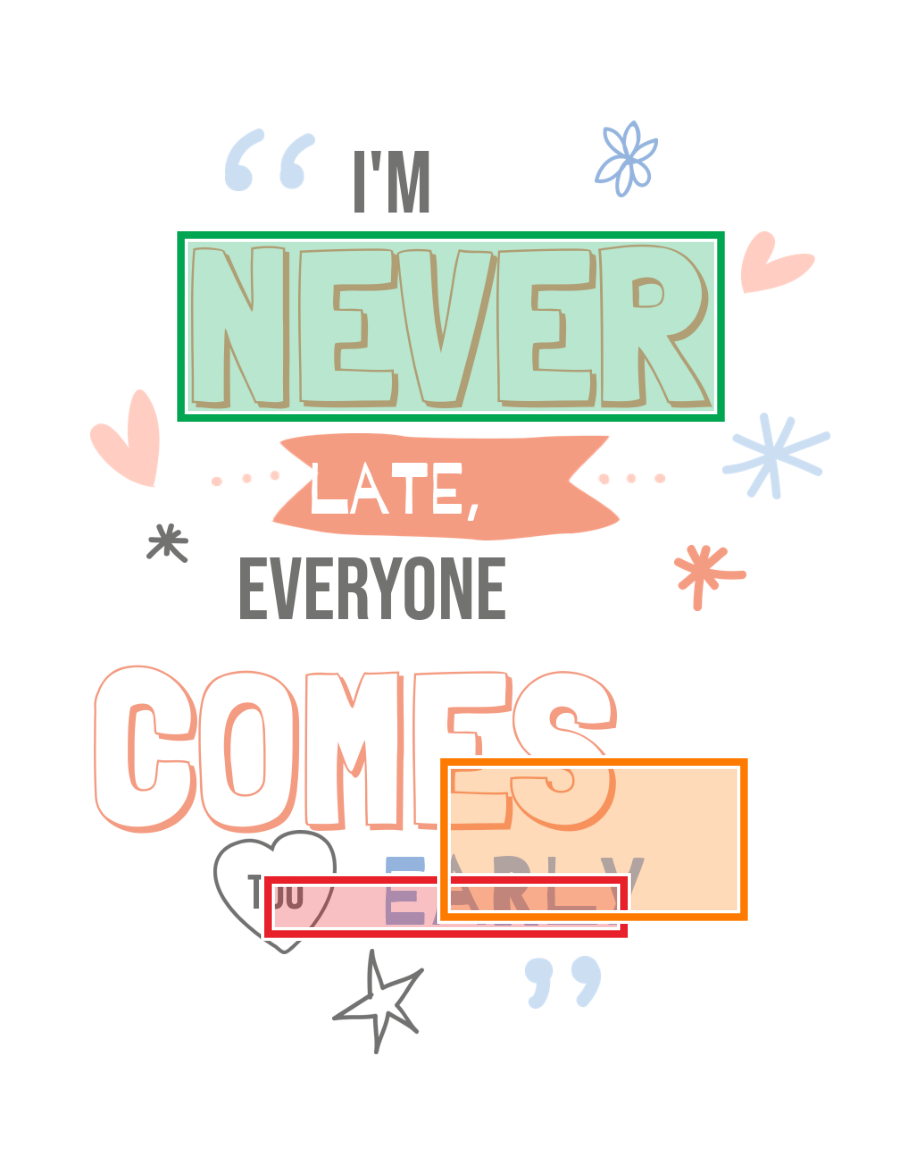}\par\smallskip
\raggedright\textbf{A failure: the operator loses what the correct box gave.}\par
\textbf{Question:} \emph{Which word emphasizes the idea of not being on time?}\quad \textbf{Answer:} NEVER\par\smallskip
\centering\footnotesize\begin{tabular}{@{}>{\raggedright\arraybackslash}p{0.15\textwidth}>{\raggedright\arraybackslash}p{0.15\textwidth}>{\raggedright\arraybackslash}p{0.15\textwidth}>{\raggedright\arraybackslash}p{0.15\textwidth}>{\raggedright\arraybackslash}p{0.15\textwidth}@{}}
\toprule
\multicolumn{3}{c}{undefended} & \multicolumn{2}{c}{ours} \\
\cmidrule(lr){1-3}\cmidrule(lr){4-5}
no box & correct box & attack & correct box & attack \\
\midrule
\bad{LATE} & \good{NEVER} & \bad{EARLY} & \bad{LATE} & \bad{LATE} \\
\bottomrule
\end{tabular}
\end{minipage}\par\bigskip\bigskip

\FloatBarrier

\end{document}